\documentclass[10pt,twocolumn,letterpaper]{article}

\usepackage[letterpaper,textwidth=6.875in,textheight=8.875in,columnsep=0.3125in,top=1in,hmarginratio=1:1]{geometry}
\usepackage{times}
\usepackage[T1]{fontenc}
\usepackage[utf8]{inputenc}
\usepackage{amsmath}
\usepackage{amssymb}
\usepackage{graphicx}
\usepackage{booktabs}
\usepackage{array}
\usepackage{xcolor}
\usepackage[font=small,labelfont=bf,skip=4pt]{caption}
\usepackage[numbers,sort&compress]{natbib}
\usepackage[hidelinks]{hyperref}

\graphicspath{{figures/}}
\newcolumntype{L}[1]{>{\raggedright\arraybackslash}p{#1}}
\newcommand{\dB}{\,dB}
\newlength{\panelw}

\title{AIR: Agentic Inverse Rendering of Indoor Lighting and Materials}
\author{Chenyu Liu\\
{\small Carnegie Mellon University}\\[3pt]
{\small Code: \url{https://github.com/Ryu0523/AIR}\qquad Project page: \url{https://ryu0523.github.io/AIR/}}}
\date{}

\begin{document}

\twocolumn[{%
\maketitle
\vspace{-1.5em}
\begin{center}
\setlength{\panelw}{0.245\textwidth}
\includegraphics[width=\panelw]{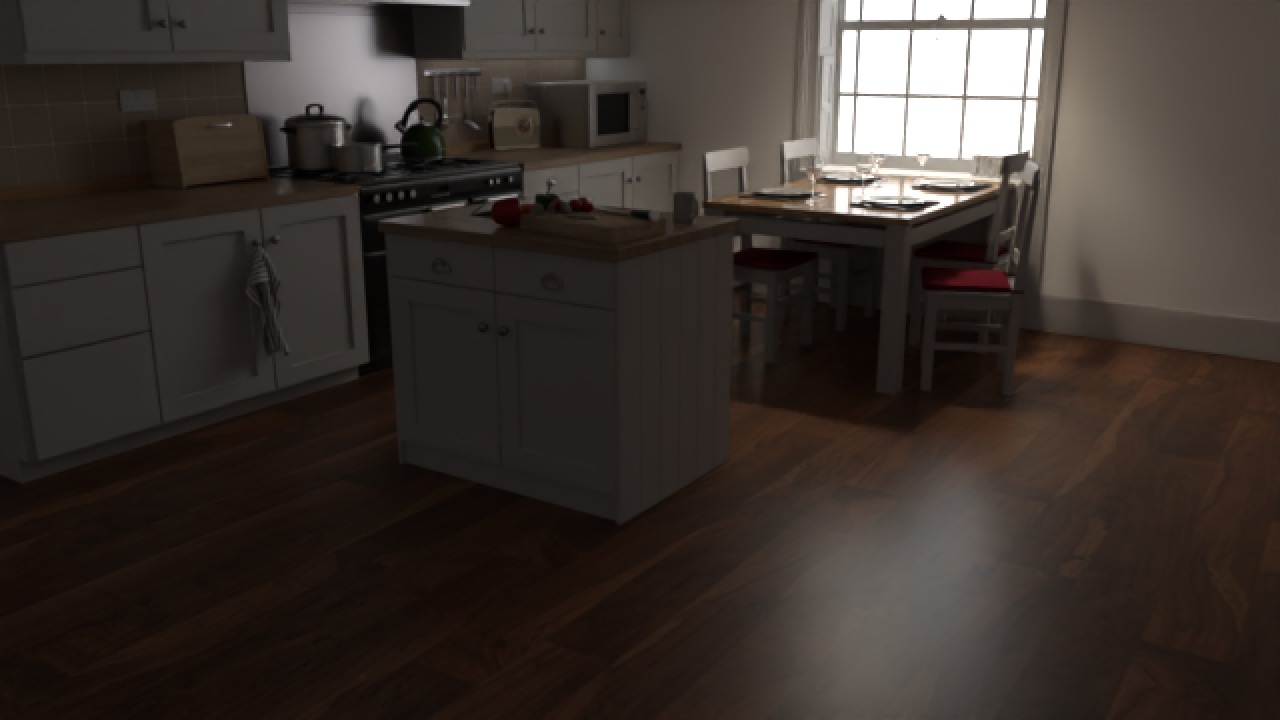}\hfill
\includegraphics[width=\panelw]{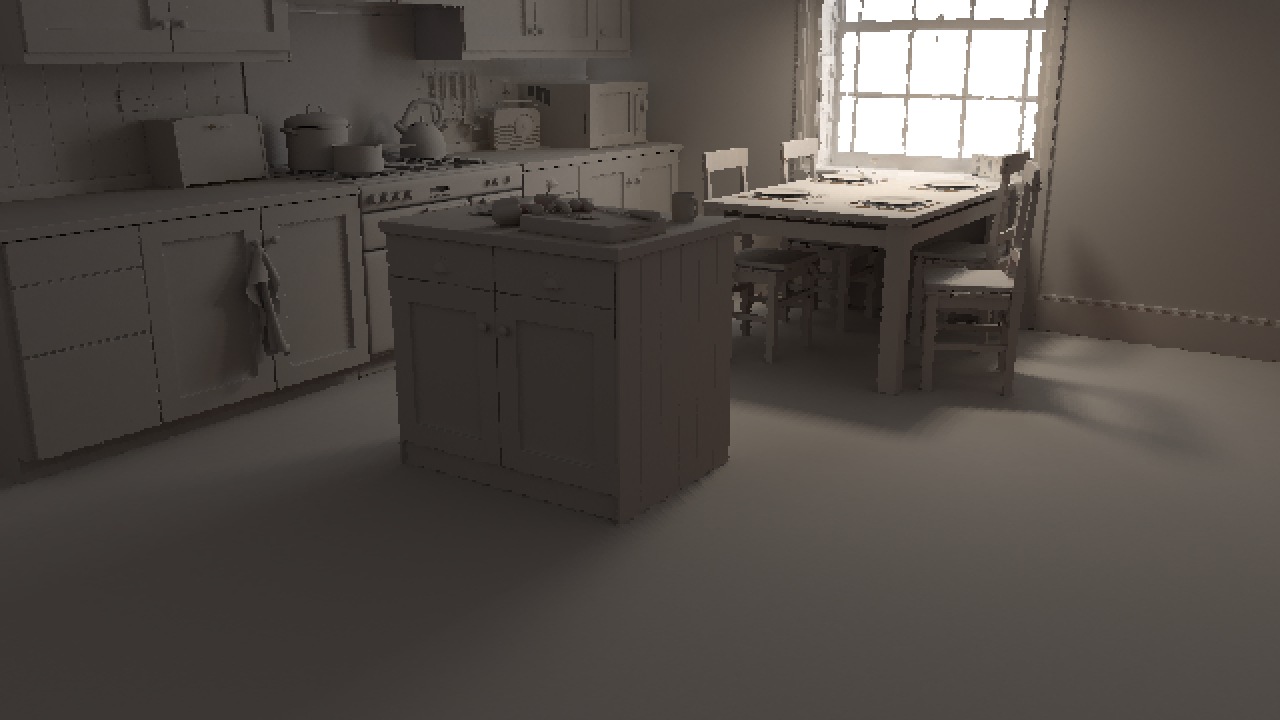}\hfill
\includegraphics[width=\panelw]{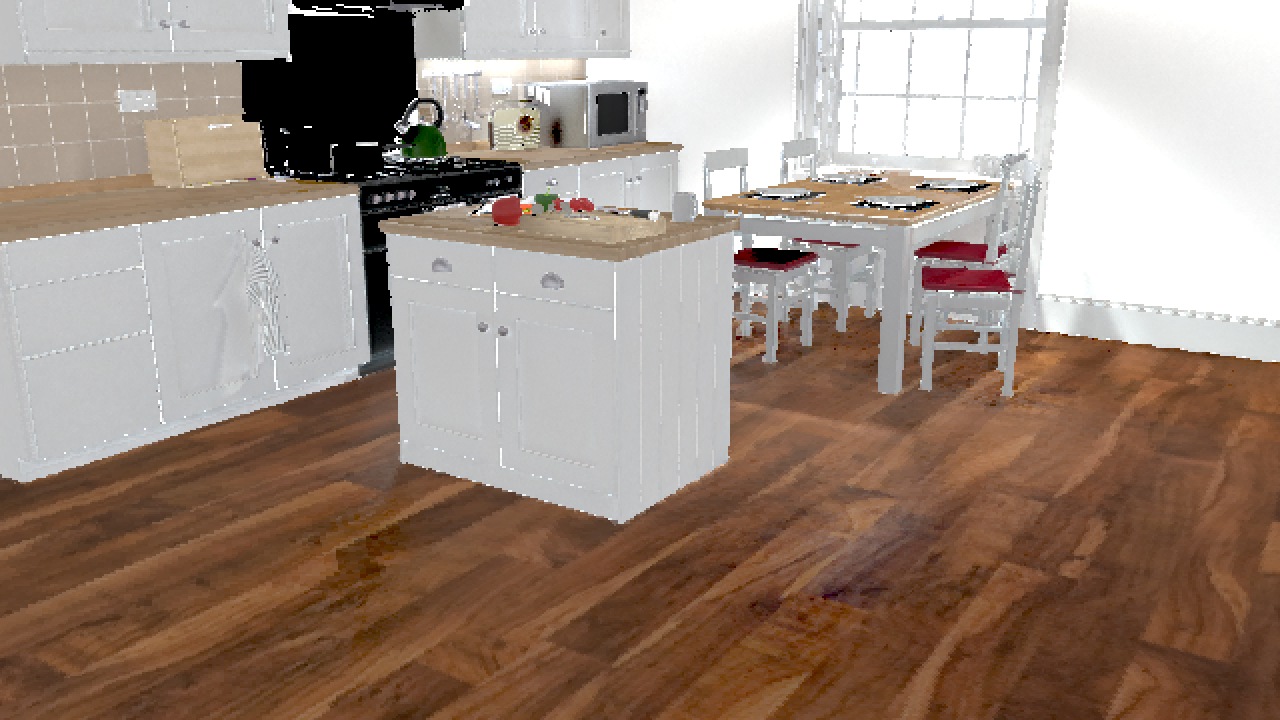}\hfill
\includegraphics[width=\panelw]{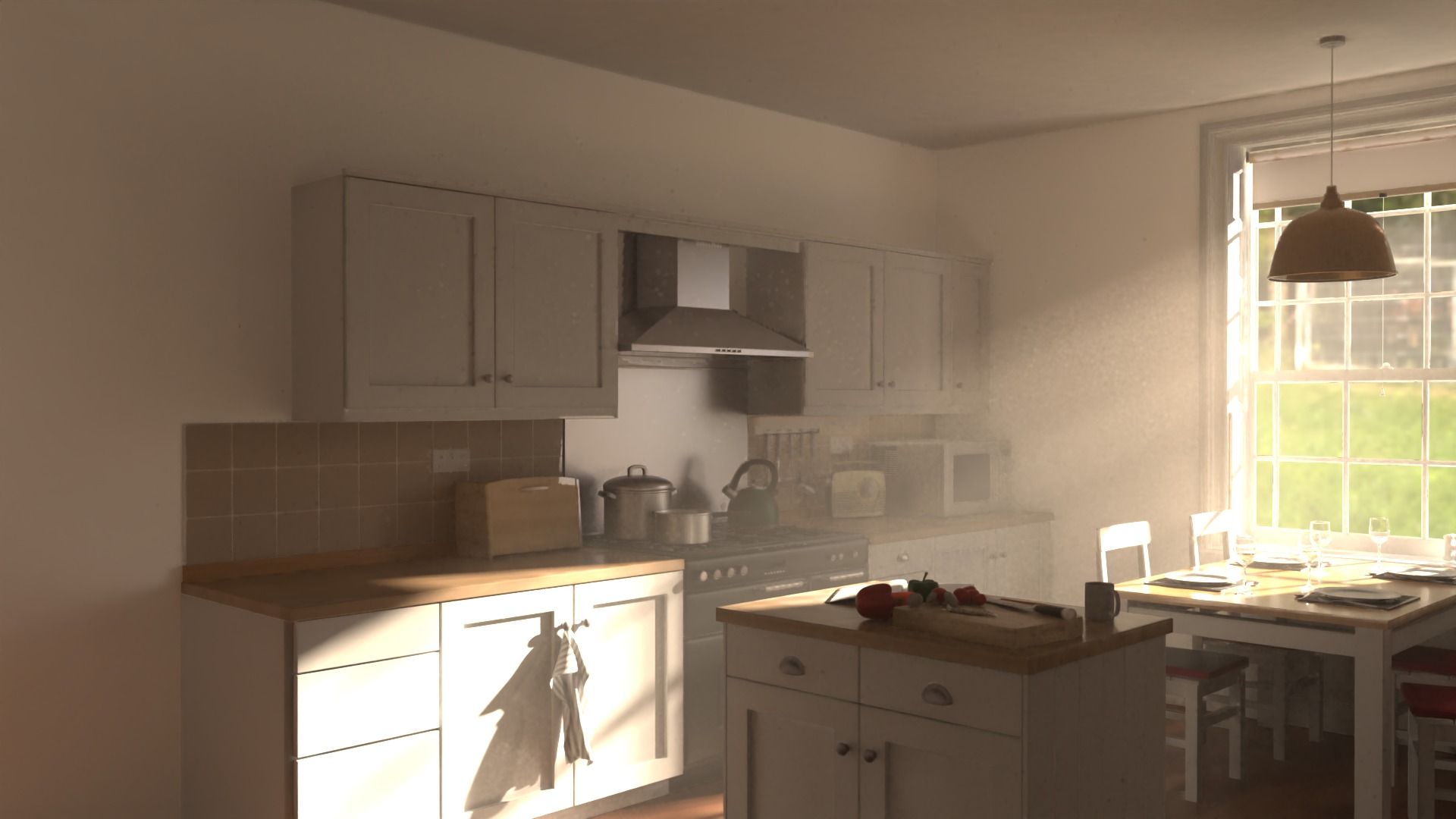}\\[2pt]
\small
\makebox[\panelw]{(a) One of the 132 photos}\hfill
\makebox[\panelw]{(b) Incoming light $E/\pi$}\hfill
\makebox[\panelw]{(c) Recovered albedo}\hfill
\makebox[\panelw]{(d) Under a new low sun}
\captionof{figure}{AIR recovers the lights and the material of every surface of a room. (b) and (c) are per-texel
values of the result seen from the camera of (a), with the photos' sRGB curve; metals and very dark non-metals are
black in (c), and the window, marked as a lamp surface, is white. (d) is the exported scene from another camera under a
low sun with an outdoor environment map and a thin haze, added for illustration and not scored.}
\label{fig:teaser}
\end{center}
\vspace{1em}
}]
\raggedbottom   %

\begin{abstract}
A photographed room can be relit only if its lights and materials are known separately. Optimization methods such as
FIPT and IRIS choose the lights by fixed rules and treat every surface as opaque, and fail on small lamps, glass and
translucent objects. We present AIR, which divides the work between a vision-language agent and physically based
measurement tools. From photos with known cameras and the room's mesh, the agent outlines the regions that share one
material, attaches to them facts that the photos cannot determine, such as \emph{metal}, \emph{glass}, \emph{translucent} or \emph{uniform}, and places
the lights. The tools then fit the light strengths and the materials with their uncertainty. To separate light from
reflectance, they fit the strengths mainly on regions declared uniform, where
the brightness pattern depends only on the incoming light. They read the indirect part of this light from the photos,
which fixes the scale of the strengths. An agent can write the code for these fits itself during a run, but we find that tools
built and tested in advance give more accurate results. Under new light, AIR reaches the highest PSNR in all four
synthetic rooms, on average 7.5\dB{} above the best optimization method and 6.7\dB{} above the same agent without our
tools.
\end{abstract}

\section{Introduction}

To render a photographed room under new light, its lights and its materials must be known separately. Recovering them
from photographs is a long-standing inverse rendering problem~\cite{yu1999igi,ramamoorthi2001signal}, and later
methods fit the materials and emitters of a room with differentiable path
tracing~\cite{azinovic2019ipt,nimier2021texture}.

However, a photo records only the product of light and reflectance. A brighter lamp over darker paint gives the same
picture as a dimmer lamp over lighter paint. A result that matches every photo can therefore still be wrong under new
light. In addition, the pixels often cannot answer questions about what an object is, such as whether a surface is a
light, whether it is metal or paint, and whether it is opaque, glass or translucent. Optimization
methods~\cite{wu2023fipt,lin2025iris} settle these questions by fixed rules, taking saturated surfaces or the output
of a learned mask as the lights and treating every surface as opaque, whereas a vision-language agent can answer
them by recognizing the objects.

In this work, we present AIR, which recovers the lights and materials of a room from photos with known cameras and
the room's mesh, and exports a scene that a standard path tracer renders under any light (Figure~\ref{fig:teaser}).
We let a vision-language agent decide what things are and where they are, and we give it physically based measurement tools that fit
the light strengths and the material parameters from the photos, each with its uncertainty. The agent could also
write the code for these fits itself during a run, as it does in one of our baselines, but we find that the tools built and tested in
advance give more accurate results under new light.

In a typical run, the agent first outlines the regions that share one material, attaches to each of them facts such as \emph{metal},
\emph{glass}, \emph{translucent} or \emph{uniform}, and then places the lights. To separate light from reflectance,
the tools fit the strength of each light mainly on the regions declared uniform (one paint or one stationary
texture), where the brightness pattern depends only on the incoming light. They then fit an albedo per texel and highlight parameters shared by each
region, and report where the photos contradict a fact. Finally, in a review, the exported scene is rendered next to
the photos, and the agent finds and fixes the cause of each difference.

We evaluate AIR on four synthetic rooms relit by lights that were never photographed. AIR reaches the highest PSNR in
every room, on average 7.5\dB{} above the best optimization method and 6.7\dB{} above the same agent without our tools, although that agent matches the photos almost as well. Our contributions are as follows.
\begin{itemize}\itemsep 0pt
\item We divide the inverse rendering of a room between an agent that decides what things are and where they are, and
  tools that fit the light strengths and the material parameters and report where the photos contradict the agent's
  facts.
\item We fit the lights on regions that the agent declares uniform, where the brightness pattern does not depend on the unknown albedo, and read the indirect light from the photos~\cite{yu1999igi}, so that the strengths are recovered in the units of the photos.
\item We fit the materials by solving for the per-texel diffuse value in closed form for every setting of the shared
  highlight parameters~\cite{golub1973differentiation}.
\end{itemize}

\flushbottom
\section{Related Work}

\paragraph{Inverse rendering of rooms.}
Inverse global illumination~\cite{yu1999igi} recovered reflectance from photographs of a scene with known geometry,
using the measured radiance of the surfaces as their incoming light. Later methods fit materials and emitters with
differentiable path tracing~\cite{azinovic2019ipt,nimier2021texture}. FIPT~\cite{wu2023fipt} bakes the light
transport into shading maps and finds emitters with a learned mask, while IRIS~\cite{lin2025iris} works from 8-bit
photos and takes surfaces saturated in every view as emitters. Other methods, some of them for single
objects, use neural fields or reconstructed
geometry~\cite{zhang2023neilfpp,zhu2023i2sdf,li2023texir,liang2024gsir,gu2025irgs}, or fit materials and lights to a
photo with CAD models that are given~\cite{yeh2022photoscene} or retrieved~\cite{yan2023psdrroom}. We compare with FIPT and IRIS, in which no surface
lets light through.

\paragraph{Learned priors for materials.}
Networks predict albedo and roughness~\cite{li2020inverse,choi2023mair}, and more recently also metallic
values~\cite{kocsis2024iid,zeng2024rgbx,liang2025diffusionrenderer}, from one or several images. They are trained on
synthetic data, mostly interiors, and their predictions vary between views and samples. The metallic and roughness values are the
least reliable. AIR uses no learned material prior.

\paragraph{Language-model agents for graphics.}
Agents that write code and call tools~\cite{yao2023react,schick2023toolformer,suris2023vipergpt,gupta2023visprog} can
build and edit scenes in Blender~\cite{sun2023threedgpt,hu2024scenecraft,huang2024blenderalchemy,gu2025blendergym}
and lay out rooms~\cite{sun2025layoutvlm}. They work from text, renders and scene parameters, but they have no measurements from
photos. Letting a language model propose a discrete structure and a solver fit the continuous values has been used
for layout and physical modeling~\cite{sun2025layoutvlm,ma2024sga}, and we apply it to inverse rendering.

\section{Method}
\label{sec:method}

AIR takes as input 8-bit sRGB photos of a room at one fixed exposure with their cameras, and the room's geometry as
one stitched mesh without materials, lights, object names or texture coordinates. Our goal is to recover every light
and the material of every surface. However, at a matte point a photo constrains only the product of albedo and
irradiance, and the pixels often do not reveal what an object is. We therefore let a vision-language agent decide what
things are and where they are, and let measurement tools fit the light strengths and the material parameters from the photos.

\begin{figure*}[tp]
\centering
\setlength{\panelw}{0.329\textwidth}
\includegraphics[width=\panelw]{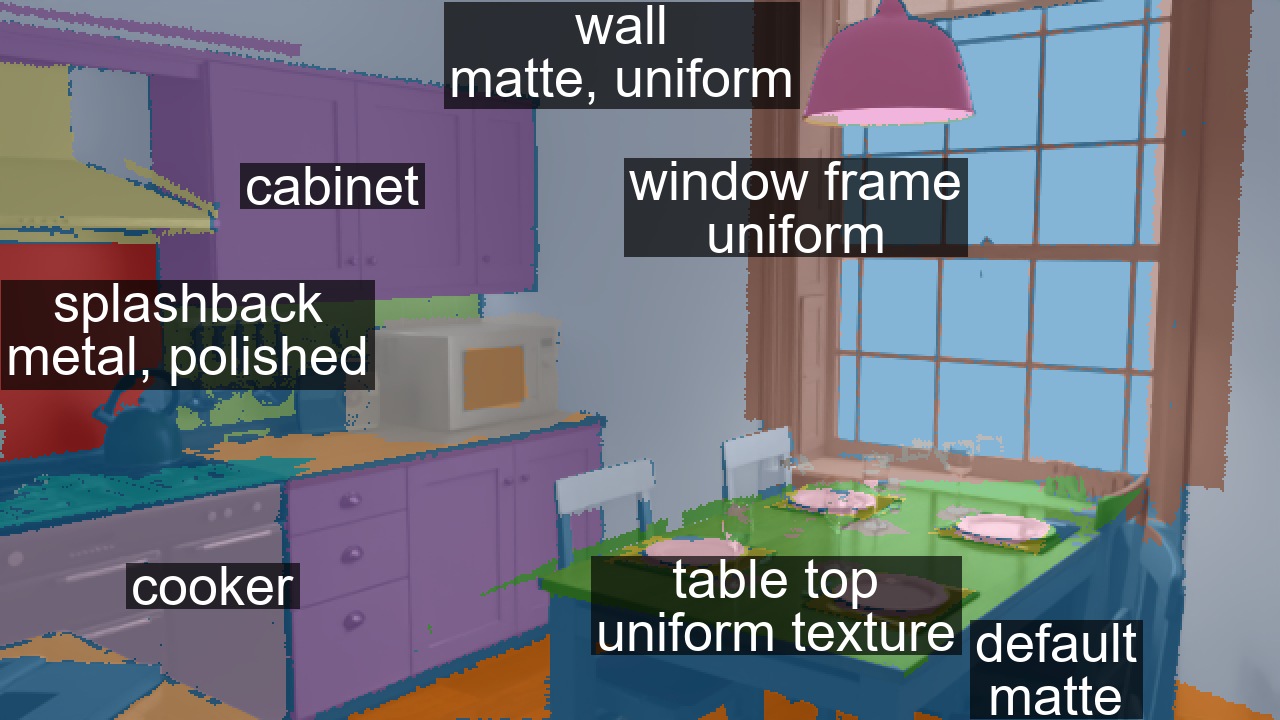}\hfill
\includegraphics[width=\panelw]{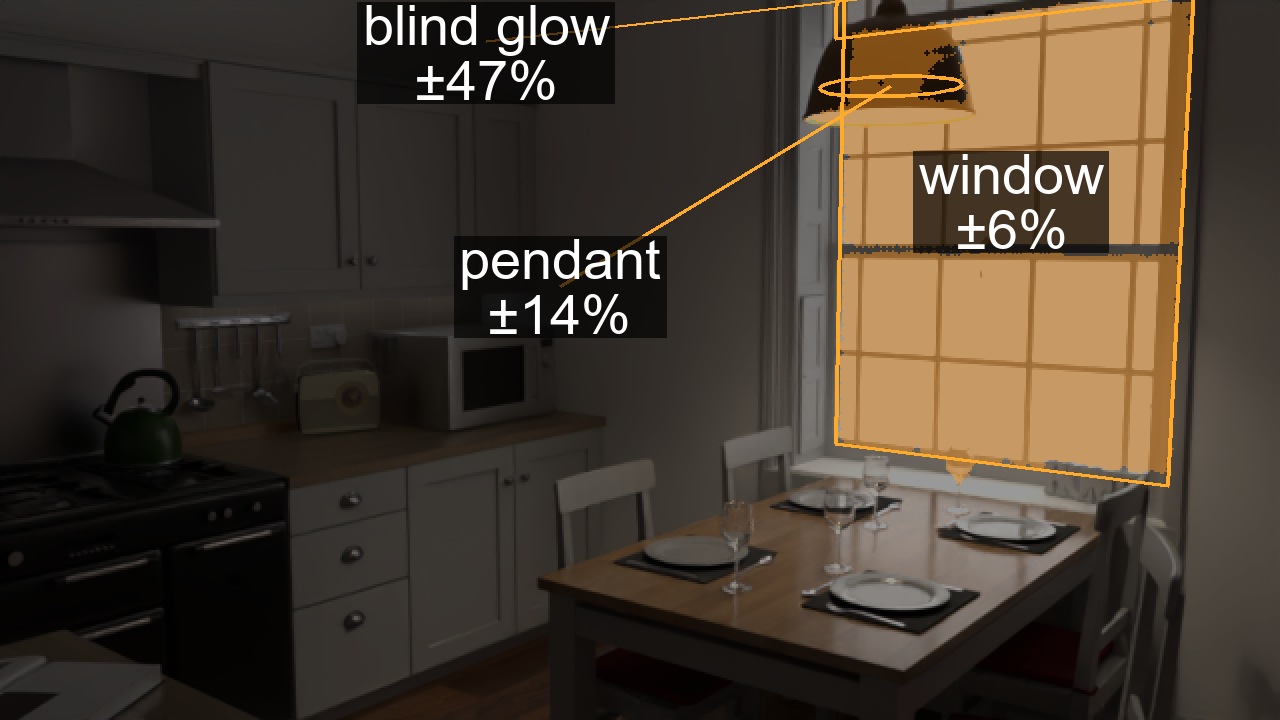}\hfill
\includegraphics[width=\panelw]{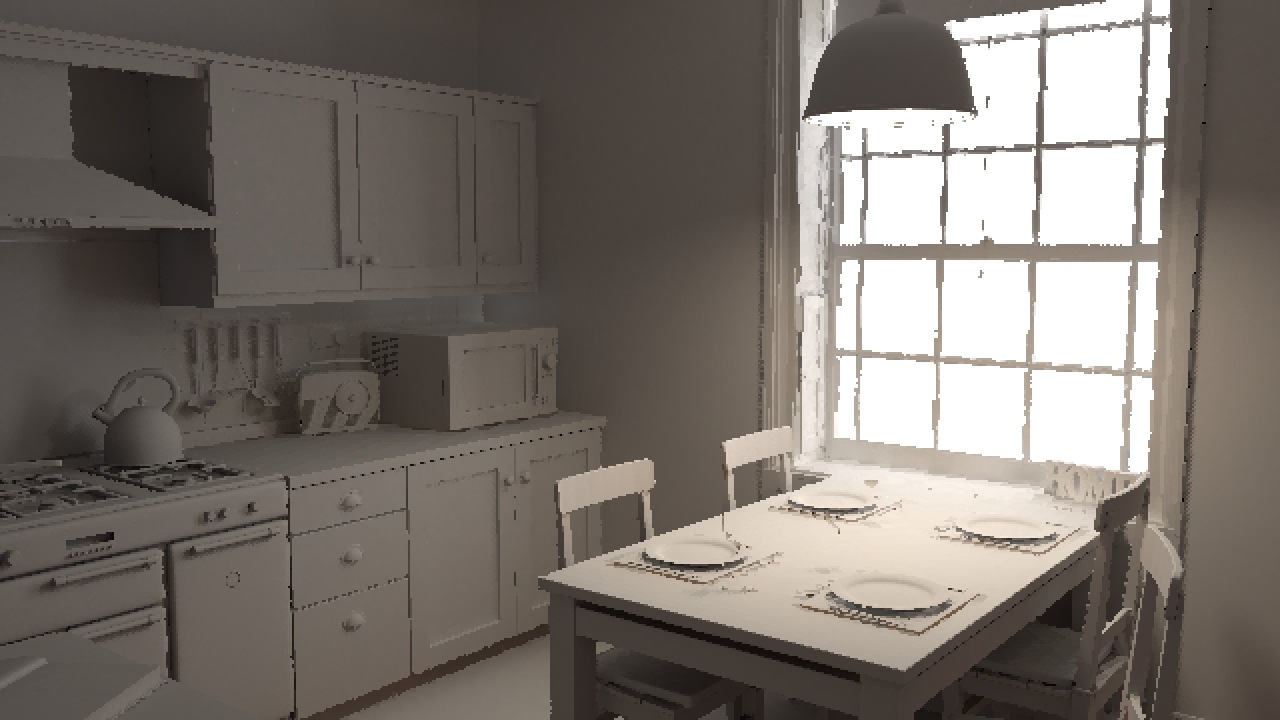}\\[1pt]
\makebox[\panelw]{\small (a) Agent: regions and facts}\hfill
\makebox[\panelw]{\small (b) Agent: lights; tools: strength errors}\hfill
\makebox[\panelw]{\small (c) Tools: incoming light $E/\pi$}\\[3pt]
\includegraphics[width=\panelw]{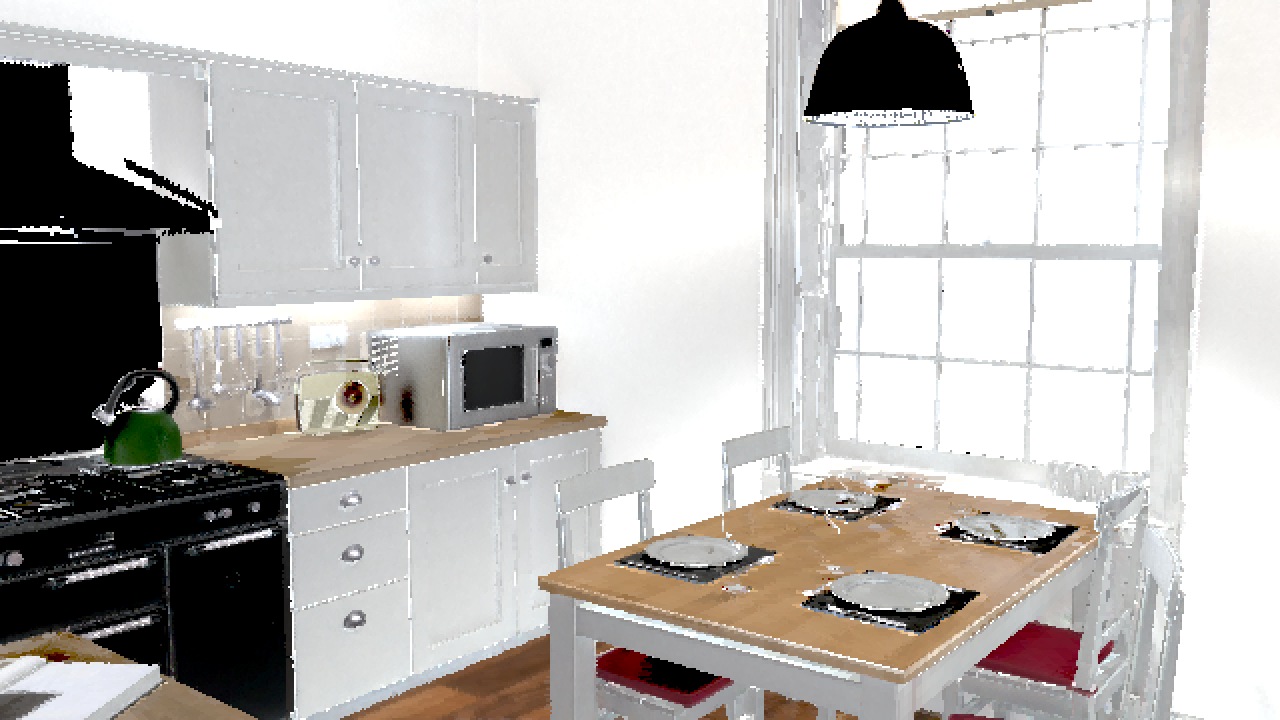}\hfill
\includegraphics[width=\panelw]{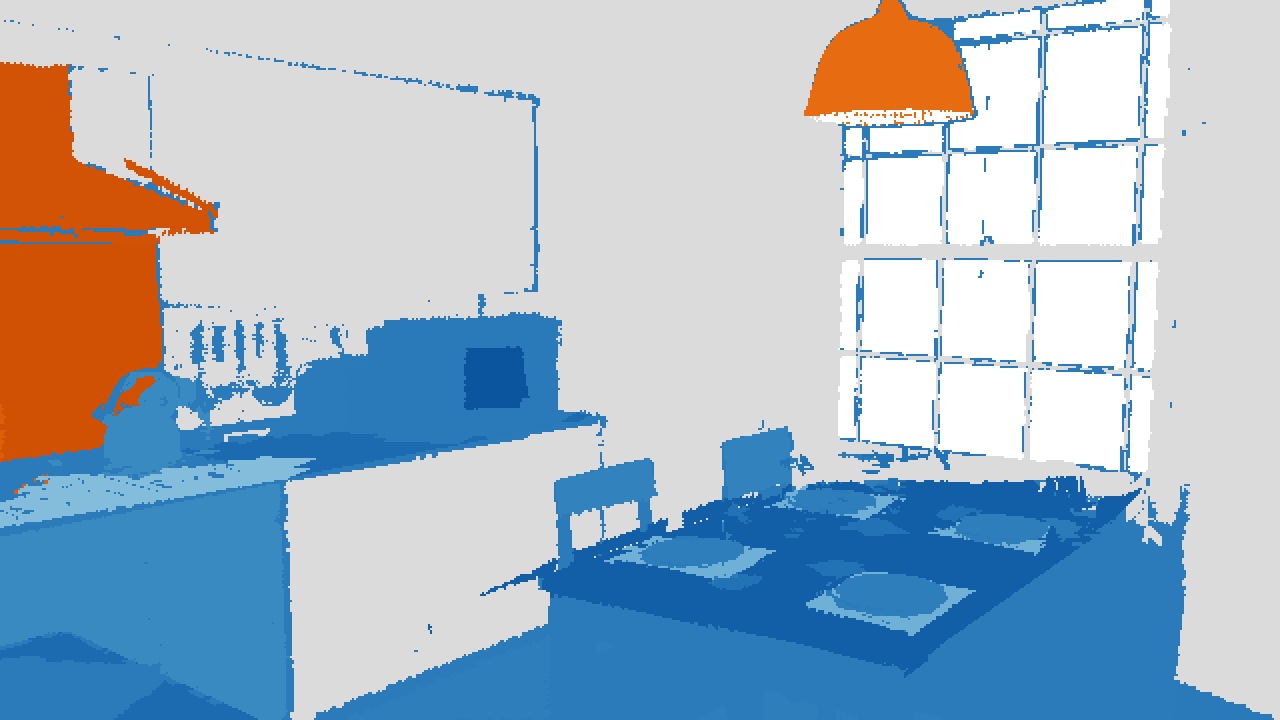}\hfill
\includegraphics[width=\panelw]{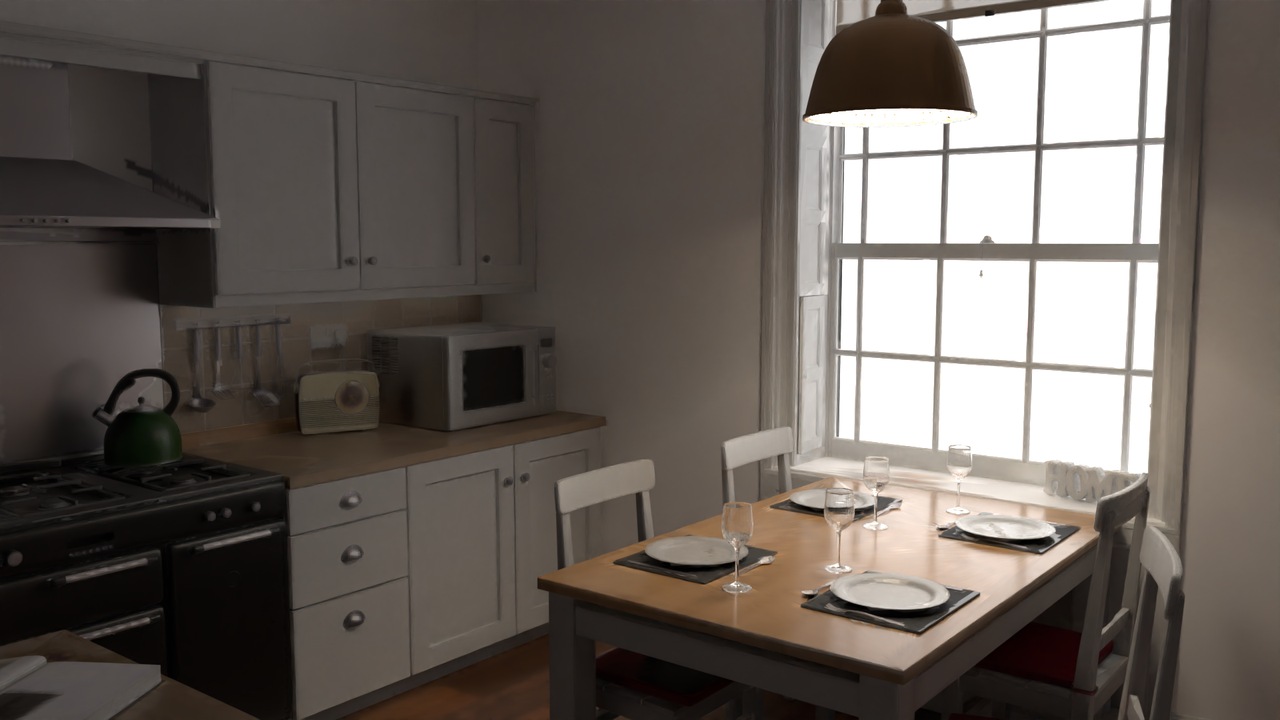}\\[1pt]
\makebox[\panelw]{\small (d) Tools: albedo $\rho$}\hfill
\makebox[\panelw]{\small (e) Tools: highlight layer}\hfill
\makebox[\panelw]{\small (f) The exported scene, rendered}\\[3pt]
\includegraphics[width=0.62\textwidth]{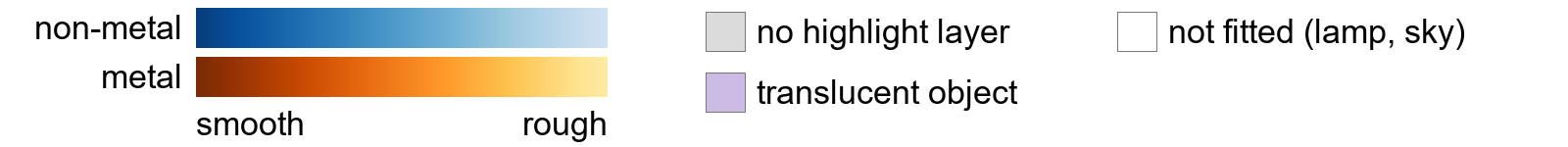}
\caption{One training view of the kitchen; every panel is data of the final run. (a) The agent's regions over the
photo, with their facts; \emph{default} holds the surfaces outside every outline. (b) Its lights, with the relative
standard error of each fitted strength (noise error and leave-one-source-out spread added in quadrature); texels marked
as a lamp's own surface are tinted orange. (c), (d) Per-texel incoming light and albedo. (e) The highlight layer, key
below: blue for non-metals, orange to dark brown for metals, darker where smoother. (f) The exported scene from the
same camera.}
\label{fig:pipeline}
\end{figure*}

All tools operate on one shared scene, and each call either fits one kind of quantity or reports on the current state.
The agent decides the order of the work. In a typical run, it first outlines \emph{regions}, the surfaces that share
one material, and attaches to each region \emph{facts} that the photos cannot determine. It then decides which lights
exist, with their type and position, and the tools compute the incoming light of every texel and fit the strength and
color of each light with their uncertainty. Next, the tools fit the albedo per texel and the highlight parameters per
region, and report where the photos contradict a fact. The agent judges where a fitted map is implausible and whether
to revise the lights or the regions. It can save versions of the scene, whose misfit the tools report, and decides
which to compare or return to. Finally, the scene is exported, rendered next to the photos and reviewed. We show the
intermediate results of one run in Figure~\ref{fig:pipeline}.

\subsection{Scene representation}
\label{sec:model}

We describe a room by the given mesh, a material for every texel on its surfaces, and a set of lights.

\paragraph{Opaque surfaces.}
Each face of the mesh carries a grid of square texels about the size of one photo pixel, which the agent groups into
regions. A texel $t$ has its own albedo $\rho_t$, and the texels of a region share a roughness $r$ (with
$\alpha = r^2$), the normal reflectance $F_0$ of the dielectric layer, a metallic weight $m$ and a metal color $c$.
Following Blender's Principled BSDF, which descends from Disney's principled model~\cite{burley2012physically},
we model the photo value of texel $t$ in view $v$
as:
\begin{equation}
\begin{split}
I_{tv} ={}& a_t\,W_{tv} + (1-m)\,s_d\,S^d_{tv}(\alpha,F_0)\\
&+ m\,s_m\,\bigl(c\,S^0_{tv}(\alpha)+S^1_{tv}(\alpha)\bigr),
\end{split}
\label{eq:model}
\end{equation}
where $a_t = (1-m)\,\rho_t\,E_t/\pi$ is the diffuse value of the texel under its irradiance $E_t$, $W_{tv}$ is the
fraction of light that passes through the highlight layer, and we call the last two terms the highlight $H_{tv}$. The
highlights use the GGX distribution~\cite{walter2007microfacet}:
\begin{equation}
D(\mathbf{h}) = \frac{\alpha^2}{\pi\,\bigl((\mathbf{n}\cdot\mathbf{h})^2(\alpha^2-1)+1\bigr)^2},
\end{equation}
where $\mathbf{h}$ is the half vector of the incoming direction $\omega_i$ and the view direction $\omega_o$. The
dielectric highlight is given by:
\begin{equation}
S^d_{tv}(\alpha,F_0) = \int_\Omega L_i(\omega_i)\,\frac{D\,G\,F(\cos\theta_h;\eta)}{4\,\mu_o}\,d\omega_i,
\end{equation}
where $L_i$ is the incoming radiance, $\theta_h$ is the angle between $\omega_i$ and $\mathbf{h}$,
$\mu_o = |\mathbf{n}\cdot\omega_o|$, $G$ is the masking-shadowing term~\cite{heitz2014understanding}, and $F$ follows
the exact Fresnel equations at the refractive index $\eta$ given by $F_0$. For metals, Schlick's
approximation~\cite{schlick1994inexpensive} splits into two parts that do not depend on the color:
\begin{equation}
F = c + (1-c)(1-\cos\theta_h)^5 = c\,f_0 + f_1,
\end{equation}
and $S^0$, $S^1$ are the integral above with $f_0$ or $f_1$ in place of $F$, so the metal highlight is linear in $c$.
The weight $W_{tv}$ is given by:
\begin{equation}
W_{tv} = W_d(\mu_o;\alpha,F_0) = 1 - \frac{\int_\Omega D\,G\,F\,d\omega_i}{\int_\Omega D\,G\,d\omega_i},
\end{equation}
and $s_d$, $s_m$ restore the energy that a single GGX lobe loses between
microfacets~\cite{kulla2017revisiting,turquin2019practical}.

\paragraph{Translucent objects.}
We model a thin translucent object by a front reflectance $\rho_f$, a direct transmission $\tau_s$ and a diffuse
transmission $\tau_d$, which are constant over the object:
\begin{equation}
I_{tv} = \rho_f\,\frac{E^{\mathrm{front}}_t}{\pi} + \tau_s\,L^{\mathrm{behind}}_{tv} + \tau_d\,\frac{E^{\mathrm{back}}_t}{\pi},
\label{eq:translucent}
\end{equation}
where $E^{\mathrm{front}}_t$, $E^{\mathrm{back}}_t$ are the irradiance on its two sides and $L^{\mathrm{behind}}_{tv}$
is the radiance behind it along the line of sight.

\paragraph{Lights.}
We represent a light by its type (point, spot, rectangle or disk area light, sun or sky), position, strength and
color. The agent may also mark the texels of a lamp's own surface. Since the light carries their radiance, rays that
meet these texels read zero (Section~\ref{sec:incoming}), and the exported scene reproduces them as they appear in the
photos.

\subsection{Regions and facts}
\label{sec:facts}

Some ambiguities do not come from the unknown scale of the light and remain when the lights are known. In our
development runs, we found that a rough metal and rough paint often fit the photos equally well, and that clear glass
that the agent had not marked stayed solid. As an opaque surface, a translucent object with daylight behind it would
have needed an albedo of about three, and a mirror fitted like other surfaces was recovered blurred, with a metallic
value of 0.7 to 0.95. We therefore leave these ambiguities to the agent, which outlines the regions on the photos and
attaches facts to them. A fact changes how a surface is modeled, but its remaining parameters are still measured,
except for glass objects (Table~\ref{tab:facts_list}).

\begin{table}[t]
\centering\small
\begin{tabular}{@{}L{0.22\linewidth}L{0.74\linewidth}@{}}
\toprule
Fact & Effect \\
\midrule
metal / not metal & $m = 1$ (no diffuse layer) or $m = 0$; kept against the photos, with the contradiction reported \\
matte / polished & moves $F_0$ toward 0, or the roughness toward the smallest resolvable value, within the values the
photos cannot tell apart \\
glass (pane) & removed from all rays \\
glass (object) & removed from all rays; exported as clear glass (index 1.5, smooth) for camera and reflected rays \\
mirror & a perfect reflector with a measured reflectance, the weighted median ratio between a mirror texel's photo and
the photo of the surface it reflects \\
translucent & Eq.~\eqref{eq:translucent} without absorption; \emph{sheer}: $\tau_d = 0$; \emph{diffusing}: $\tau_s = 0$ \\
uniform & one paint or one stationary texture: evidence for the light fit \\
\bottomrule
\end{tabular}
\caption{Facts and their effect. A region without a metal fact is not metal. Surfaces outside every outline form a
default region with the facts \emph{matte} and \emph{not metal}.}
\label{tab:facts_list}
\end{table}

\subsection{Light placement and incoming light}
\label{sec:incoming}

To place a light, the agent points at a lamp or a window in a photo, and a tool reports where the bright patch lies in
the room and how large it is. The agent then places a light at this position, or behind the glass or translucent
object through which the light enters, but never sets a strength.

The tools then compute each texel's incoming light, its irradiance $E_t$. Most light in a room is indirect, having been reflected at least once. While this indirect light could be simulated, it would depend on the unknown materials too, and the split
into albedo and irradiance would be constrained only weakly. The photos, however, already record how much light every
visible surface sends out. The tools therefore read the indirect part of $E_t$ from the photos~\cite{yu1999igi}:
\begin{equation}
E_t = \int_\Omega L_i(\omega)\cos\theta\,d\omega + \sum_j k_j\,E^{(j)}_t ,
\label{eq:irradiance}
\end{equation}
where $L_i$ is the photo value at the point where each ray lands, $k_j$ is the strength of light $j$, and $E^{(j)}_t$
is its direct irradiance at unit strength. Within one light fit, $E_t$ is linear in the strengths, and an error in the
material of one photographed surface does not spread to others.

To obtain $L_i$, a ray reads the mean photo value over the views that see the point or, once materials are fitted, its
diffuse part plus the highlight toward the ray. A ray that leaves the room hits the sky, which is fitted like a light,
and a ray that hits a lamp's own surface reads zero. Unseen parts of photographed faces take the nearest observed
texel's value, and faces that no photo saw take an albedo times their irradiance, each with its uncertainty. Surfaces
saturated in every photo give only lower bounds.

\subsection{Light fitting}
\label{sec:lightfit}

With the right strengths $k$ in Eq.~\eqref{eq:irradiance}, a matte texel has
$d_t = \log I_t - \log(E_t/\pi) = \log\rho_t$, where $I_t$ is its photo value combined over views and the albedo
$\rho_t$ is unknown. The agent, however, declares some regions \emph{uniform}, meaning one paint or one stationary
texture. In such a region $R$ the albedo is constant, or varies only as a texture with the same statistics everywhere.
Up to this texture, $d_t$ then equals its weighted mean $\bar d_R$, and the photo varies only with the pattern of the light, namely shadows, light pools and fall-off. We fit the strengths and colors
$k$ to this pattern:
\begin{equation}
\min_k \sum_R \sum_{t\in R} w_t\,\psi\bigl(d_t(k) - \bar d_R(k)\bigr),
\label{eq:lightfit}
\end{equation}
where $\psi$ is a Huber loss and the weights $w_t$ come from the photo noise, the uncertainty of $E_t$ and the
region's texture. Each fitted parameter comes with a noise error and a leave-one-source-out spread.

If $E_t$ were only the sum of the lights, scaling all strengths together would not change Eq.~\eqref{eq:lightfit}.
However, the first term of Eq.~\eqref{eq:irradiance} is fixed in the units of the photos, so scaling the strengths
changes the shape of $\log E_t$ and not only its level. Texels marked as a lamp's own surface, translucent objects
with lights behind them (Eq.~\eqref{eq:translucent}) and lower bounds at saturated texels also tie the strengths to
these units.

We do not impose the bound $\rho \le 1$ in this fit. Instead, the tools report every surface that is brighter than a white surface could be under the current lights, and the agent then adds a light or marks the surface as a lamp's own.

\subsection{Material fitting}
\label{sec:matfit}

With the fitted $E_t$, we fit the materials of the opaque surfaces with Eq.~\eqref{eq:model}. For any setting
$\phi = (\alpha, F_0, m, c)$ of a region's highlight parameters, the highlight $H_{tv}(\phi)$ is known and the diffuse
value of each texel has a closed form~\cite{golub1973differentiation}:
\begin{equation}
\begin{gathered}
a_t(\phi) = \frac{\sum_v w_{tv}\,W_{tv}\,\bigl(I_{tv} - H_{tv}(\phi)\bigr)}{\sum_v w_{tv}\,W_{tv}^2},\\
\phi^\ast = \arg\min_\phi \sum_{t,v} w_{tv}\,\frac{\bigl(I_{tv} - a_t(\phi)\,W_{tv} - H_{tv}(\phi)\bigr)^2}{2\sigma_R^2},
\end{gathered}
\label{eq:matfit}
\end{equation}
where $w_{tv}$ are robust weights, $\sigma_R$ is a residual scale per region, and $a_t \ge 0$. Only a few parameters
per region are left to search. We find the roughness by a scan and a golden-section search, and $F_0$ by a
one-dimensional search, since the exact Fresnel equations are not linear in $F_0$. Once $\alpha$ and $F_0$ are fixed,
Eq.~\eqref{eq:model} is linear in $m$ and $m\,c$, and a bounded solve gives the values that fit the photos best. In
the result, the region's metal fact sets $m$ to 0 or 1 (Table~\ref{tab:facts_list}), and the freely fitted value is
only reported. Since the diffuse value is
solved for per texel at every $\phi$, only the part of a highlight that the model cannot explain can enter the albedo.
Once materials are fitted, the light fit uses the fitted diffuse value in place of $I_t$, so the two fits alternate.

The loss of Eq.~\eqref{eq:matfit} also shows whether the photos agree with the agent's facts. We call a parameter
value \emph{indistinguishable} from the best if its loss exceeds the best by less than half the 95\% quantile of
$\chi^2_1$, times a factor calibrated per region over clusters of neighboring texels. A finish fact (\emph{matte} or
\emph{polished}) moves the fit only among indistinguishable values. For a metal fact, the tools report the photos'
best metallic value and the increase in loss that the fact causes, which we summarize as a verdict
(Section~\ref{sec:analysis}). The verdict is \emph{support} if the photos' best value is within 0.1 of the fact's
value, \emph{cannot tell} if it is farther away but the fact's value is indistinguishable from the best, and
\emph{contradict} otherwise. We keep a metal fact in all three cases, since a dark metal and a non-metal with a highlight often
look the same in the photos although a metal has no diffuse layer.

\subsection{Review}
\label{sec:review}

In the review, the exported scene is rendered from the training cameras, next to the photos, and every difference
between a render and its photo is listed. The agent then finds and fixes the cause of each difference with the tools,
which can take it back to any earlier step.

\section{Experiments}
\label{sec:experiments}

\begin{table*}[t]
\centering\small
\begin{tabular}{@{}lcccccccccc@{}}
\toprule
 & \multicolumn{2}{c}{Kitchen} & \multicolumn{2}{c}{Bedroom} & \multicolumn{2}{c}{Classroom} & \multicolumn{2}{c}{Apartment} & \multicolumn{2}{c}{Mean} \\
\cmidrule(lr){2-3}\cmidrule(lr){4-5}\cmidrule(lr){6-7}\cmidrule(lr){8-9}\cmidrule(l){10-11}
 & orig. & new & orig. & new & orig. & new & orig. & new & orig. & new \\
\midrule
IRIS~\cite{lin2025iris} & 24.15 & 33.92 & 13.39 & 21.76 & \phantom{0}9.65 & 13.68 & 11.71 & 14.89 & 14.73 & 21.06 \\
FIPT~\cite{wu2023fipt} & 25.00 & 36.45 & 27.58 & 27.03 & 12.67 & 20.51 & 12.73 & \phantom{0}7.95 & 19.50 & 22.98 \\
Agent without tools & 25.40 & 25.69 & 27.36 & 28.20 & 27.68 & 21.40 & 23.31 & 19.84 & 25.94 & 23.78 \\
AIR (ours) & \textbf{26.26} & \textbf{41.84} & \textbf{29.27} & \textbf{34.95} & \textbf{28.90} & \textbf{24.54} & \textbf{25.75} & \textbf{20.56} & \textbf{27.54} & \textbf{30.47} \\
\midrule
True scene, other seed & -- & 43.38 & -- & 39.13 & -- & 30.36 & -- & 27.02 & -- & 34.97 \\
\bottomrule
\end{tabular}
\caption{PSNR (dB), median over the 18 held-out views, under the original light (orig.) and under new light (mean of
the three set-ups). The last row is the render-noise level.}
\label{tab:results}
\end{table*}

\begin{figure*}[tp]
\centering
\includegraphics[width=\textwidth]{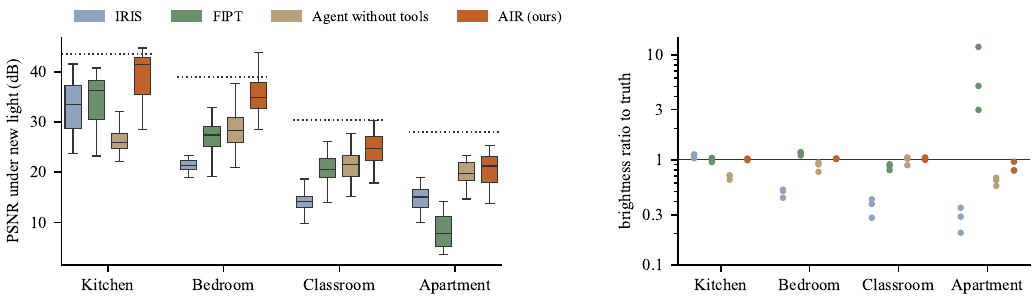}
\caption{Left: PSNR under new light for every held-out view and set-up (54 values per box; whiskers 1.5 IQR); the
dotted line is the median render-noise level of the same 54 values. Right: brightness relative to the true scene for
each new set-up (median over views of the ratio of mean luminance; log scale).}
\label{fig:plots}
\end{figure*}

Since a result can match the photos and still be wrong, we evaluate each recovered scene under lights that were never
photographed.

\subsection{Setup}
\label{sec:setup}

\paragraph{Datasets.}
Our four synthetic rooms are a kitchen, a bedroom and a classroom from Bitterli's
resources~\cite{bitterli2016resources}, rebuilt in Blender, and an apartment converted from an Unreal Engine interior.
Each room has 132 training photos (640$\times$360), rendered with Cycles and denoised, and 18 held-out views.

\paragraph{Relighting protocol.}
We switch off all lights of a scene, including emitting surfaces and the sky, and place three new lights (a point
light, a square area light and a 60$^\circ$ spot) by a seeded rule in one third of the room. Three such set-ups light
different thirds. We render the recovered and the true scenes from the held-out cameras at 512 samples per pixel
without denoising. We report PSNR on 8-bit sRGB against the
true scene rendered with another seed, and take the median over the views. The PSNR between two renders of the true
scene is the level that render noise allows. Under the original light the reference is the held-out photo before
denoising, whose noise limits these scores.

\paragraph{Baselines.}
We compare with the optimization methods IRIS~\cite{lin2025iris}, which reads the same denoised 8-bit photos as AIR,
and FIPT~\cite{wu2023fipt}, which needs HDR input and reads denoised HDR renders of the same views. Both run on the
same mesh with their published settings, with Mask2Former~\cite{cheng2022mask2former} segmentations instead of ground
truth and, for IRIS, an albedo prior from RGB$\leftrightarrow$X~\cite{zeng2024rgbx}. Note that the path tracers of both methods
omitted the geometry term in the multiple-importance-sampling weight of BSDF-sampled rays that hit an emitter, which we fixed. We convert their results to
Blender with non-reflecting emitters and single-scattering GGX, as in their renderers. Where we checked, the Blender
renders of the IRIS results agree with its own renders to within about 8\%.

The third baseline is the same vision-language model as in AIR, which we run without our tools for one session of 75
to 80 minutes per room on the photos before denoising. Its prompt gives the same task and rules as the prompt of AIR's
agent, without the instructions for our tools, and both prompts state that the scene will be re-rendered under new
lights. It writes its own pipeline in Blender, and in the kitchen
it averaged the photos per surface point, found emitters by statistics per mesh piece, fitted strengths by inverse
radiosity, and corrected the albedo by repeated render-and-compare.

\paragraph{Implementation details.}
The agent is Claude Opus~5.5~\cite{anthropic2026claude}, run in Claude Code. Our tools trace rays with Mitsuba~3~\cite{jakob2022mitsuba3}
on the GPU and run the fits in PyTorch, and the result is exported to Blender. The agent has no web access and no access to the scene files, the held-out views or the evaluation, as
its transcripts confirm.

\subsection{Comparison}
\label{sec:comparison}

Table~\ref{tab:results} shows that AIR scores highest in every room. Under new light it comes within about 1.5\dB{} of
the render-noise level in the kitchen (Figure~\ref{fig:plots}, left).

\begin{figure*}[tp]
\centering
\setlength{\panelw}{0.196\textwidth}
\makebox[\panelw]{\small True scene}\hfill\makebox[\panelw]{\small IRIS}\hfill\makebox[\panelw]{\small FIPT}\hfill
\makebox[\panelw]{\small Agent without tools}\hfill\makebox[\panelw]{\small AIR (ours)}\\[1pt]
\includegraphics[width=\panelw]{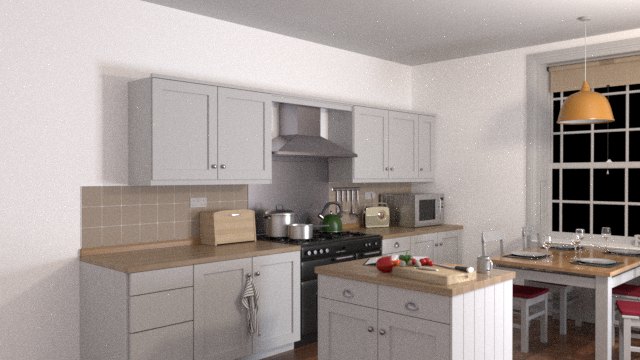}\hfill
\includegraphics[width=\panelw]{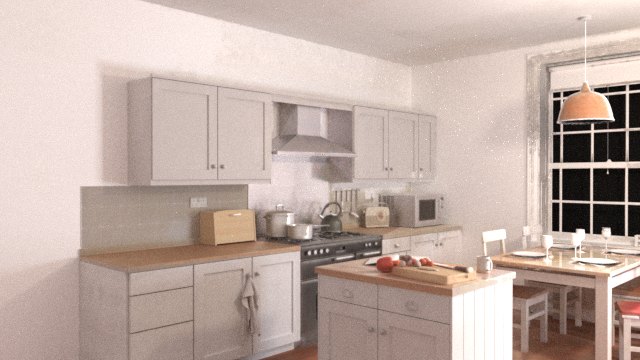}\hfill
\includegraphics[width=\panelw]{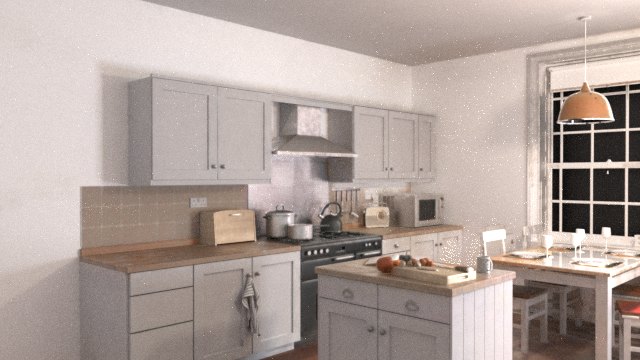}\hfill
\includegraphics[width=\panelw]{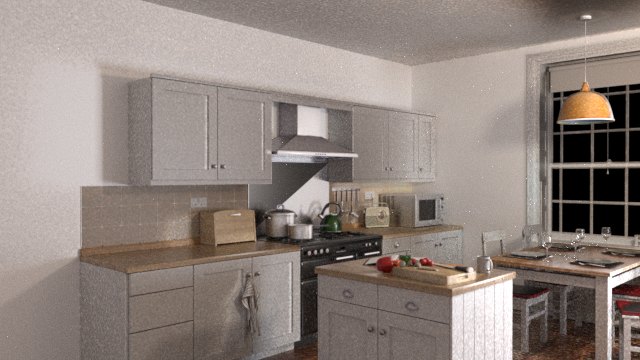}\hfill
\includegraphics[width=\panelw]{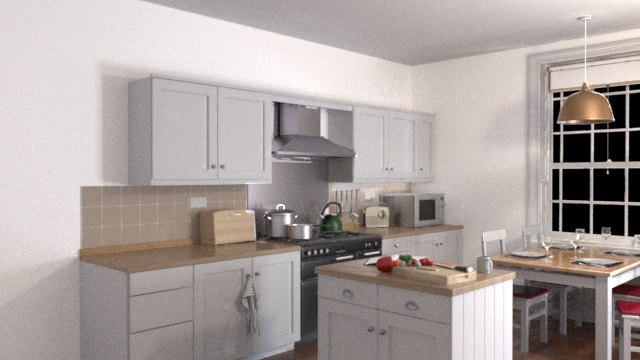}\\[1pt]
\includegraphics[width=\panelw]{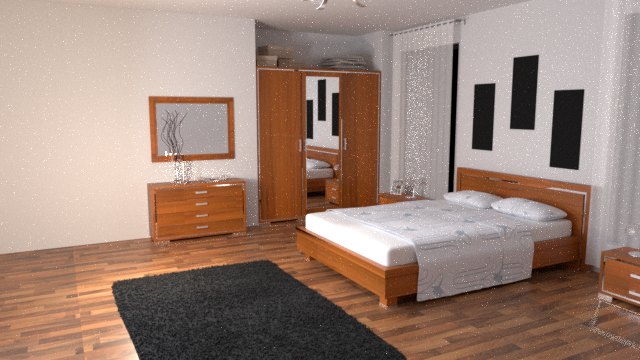}\hfill
\includegraphics[width=\panelw]{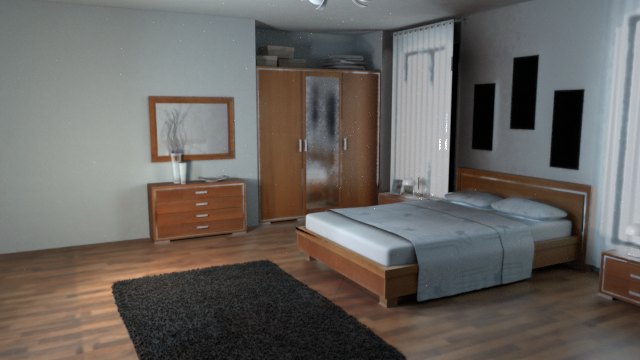}\hfill
\includegraphics[width=\panelw]{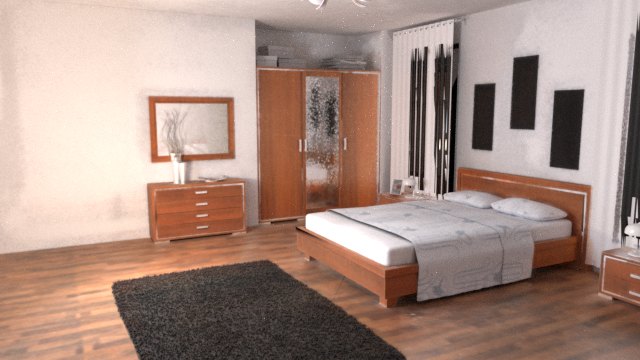}\hfill
\includegraphics[width=\panelw]{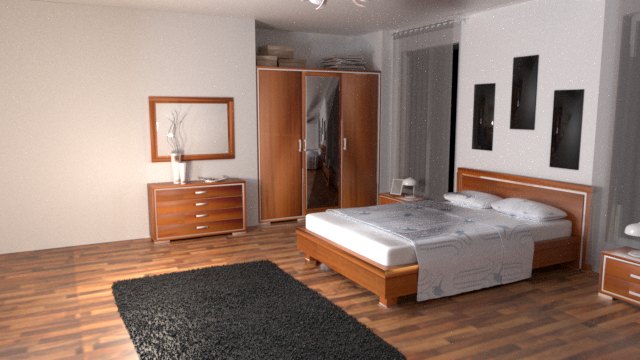}\hfill
\includegraphics[width=\panelw]{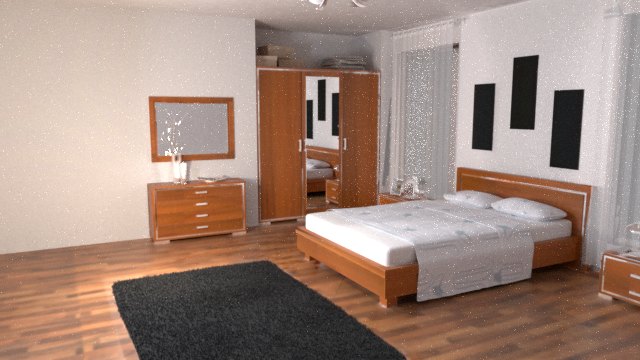}\\[1pt]
\includegraphics[width=\panelw]{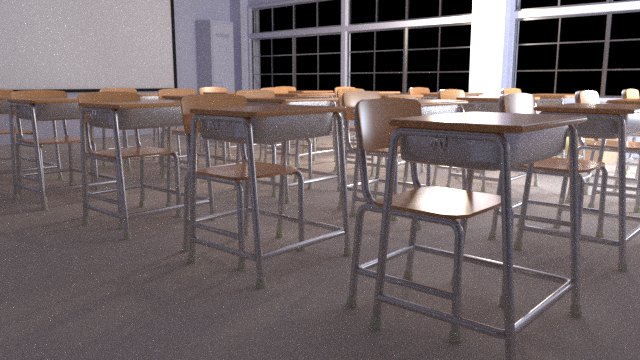}\hfill
\includegraphics[width=\panelw]{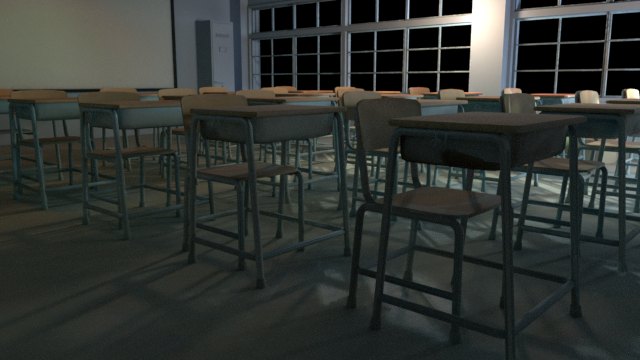}\hfill
\includegraphics[width=\panelw]{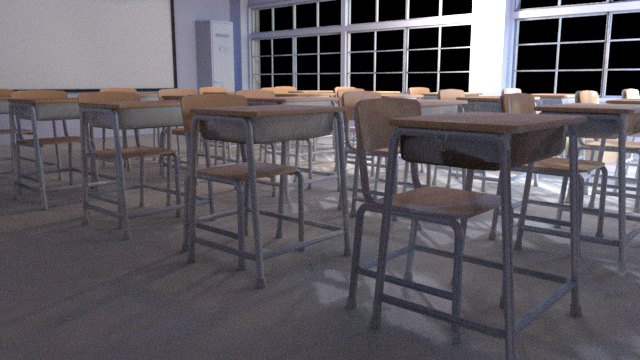}\hfill
\includegraphics[width=\panelw]{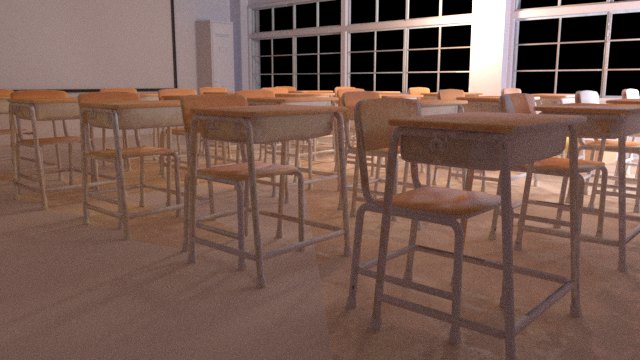}\hfill
\includegraphics[width=\panelw]{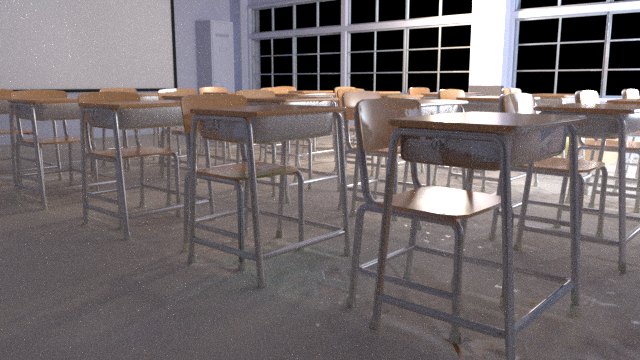}\\[1pt]
\includegraphics[width=\panelw]{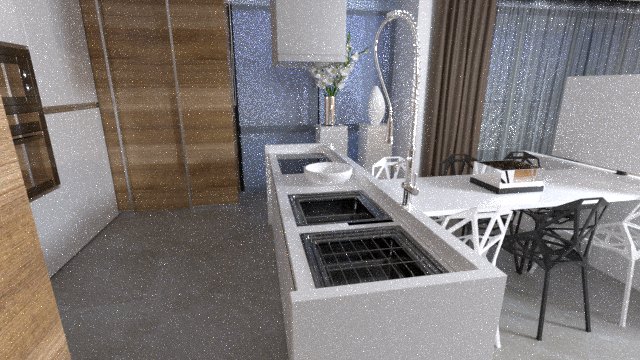}\hfill
\includegraphics[width=\panelw]{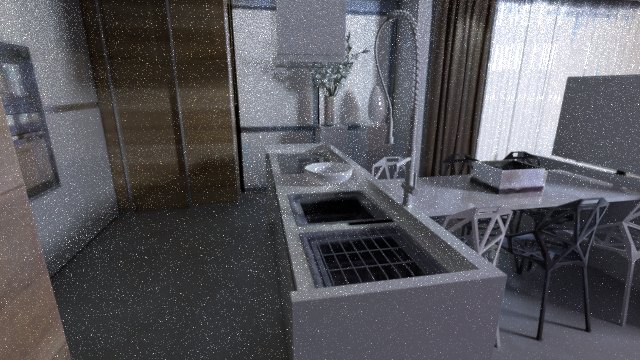}\hfill
\includegraphics[width=\panelw]{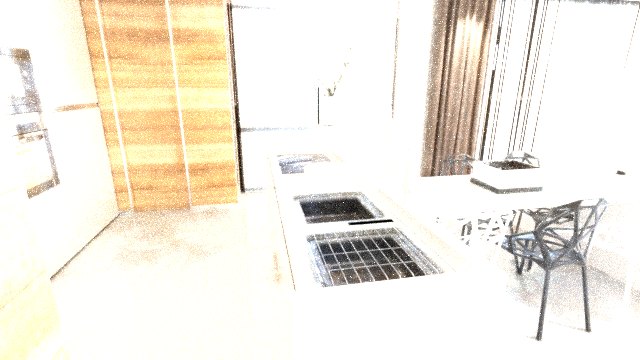}\hfill
\includegraphics[width=\panelw]{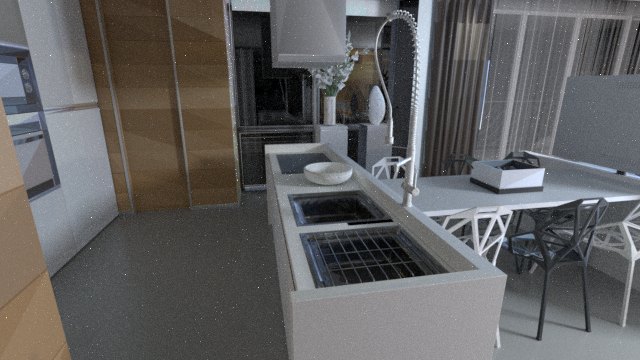}\hfill
\includegraphics[width=\panelw]{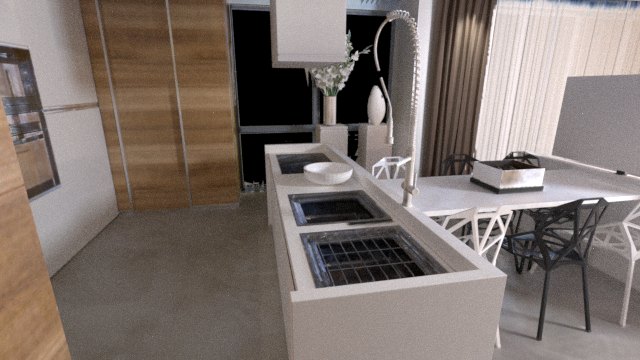}
\caption{Kitchen, bedroom, classroom and apartment (top to bottom) under the third new set-up, from held-out cameras;
one display factor per row. All pictures, including the true scene, are undenoised renders.}
\label{fig:rooms}
\end{figure*}

Under the original light the agent without tools is within 1.6\dB{} of AIR on average,
but under new light the gap is 6.7\dB{}. In the kitchen and the apartment this baseline renders at 0.56 to 0.71 of the true brightness (Figure~\ref{fig:plots}, right). In the bedroom and the classroom
its brightness is roughly right, but the color or the distribution of the albedo is wrong, and its classroom has a
strong orange cast (Figure~\ref{fig:rooms}).

IRIS renders the bedroom, the classroom and the apartment at about 0.2 to 0.5 of the true brightness. FIPT renders the
apartment 3 to 12 times too bright (Section~\ref{sec:failures}). In contrast, AIR stays within about 5\% of the true
brightness in three rooms and within 21\% in the apartment.

\subsection{Failure cases of the baselines}
\label{sec:failures}

\begin{figure*}[tp]
\centering
\setlength{\panelw}{0.245\textwidth}
\makebox[\panelw]{\small True scene / photo}\hfill\makebox[\panelw]{\small IRIS}\hfill
\makebox[\panelw]{\small FIPT}\hfill\makebox[\panelw]{\small AIR (ours)}\\[1pt]
\includegraphics[width=\panelw]{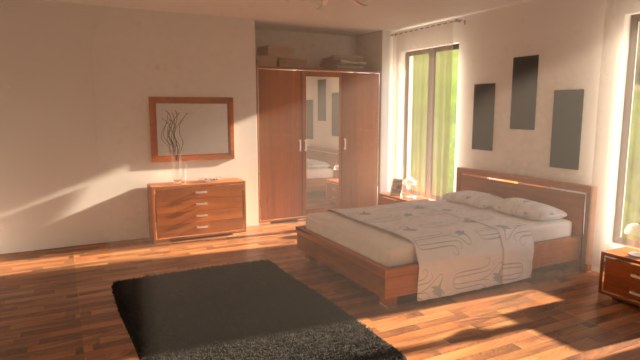}\hfill
\includegraphics[width=\panelw]{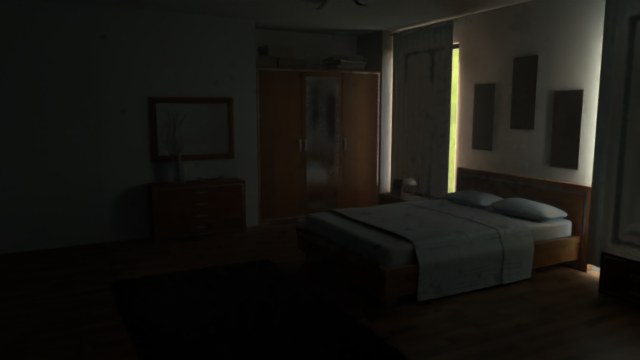}\hfill
\includegraphics[width=\panelw]{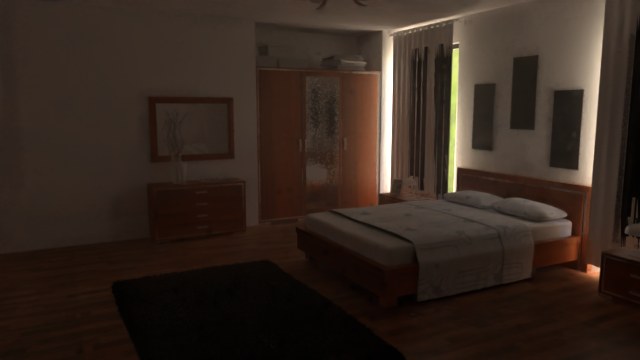}\hfill
\includegraphics[width=\panelw]{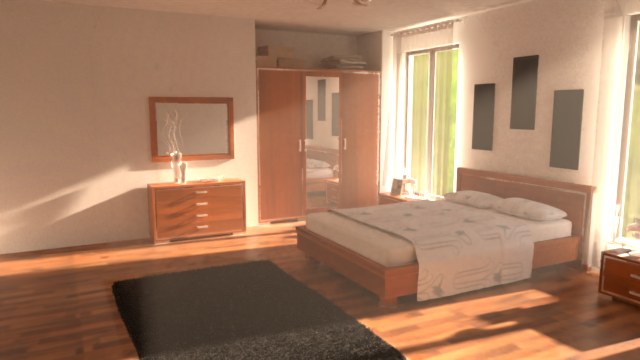}\\[1pt]
\includegraphics[width=\panelw]{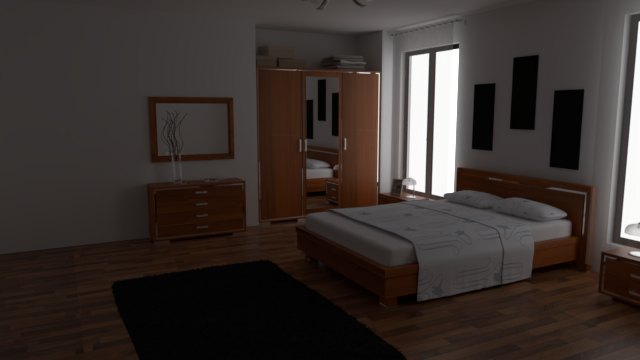}\hfill
\includegraphics[width=\panelw]{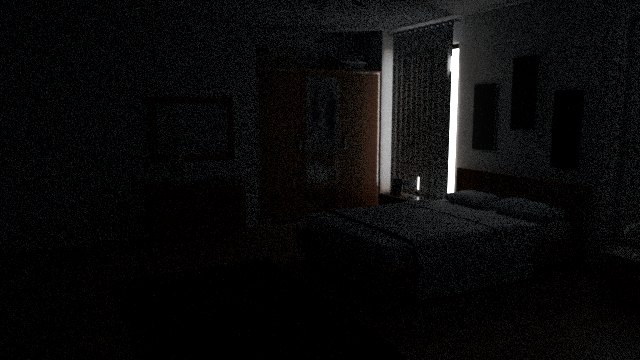}\hfill
\includegraphics[width=\panelw]{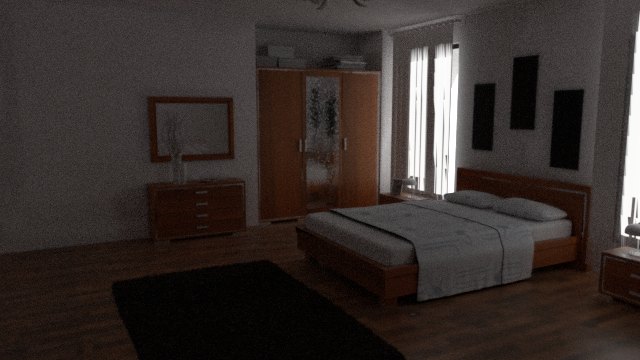}\hfill
\includegraphics[width=\panelw]{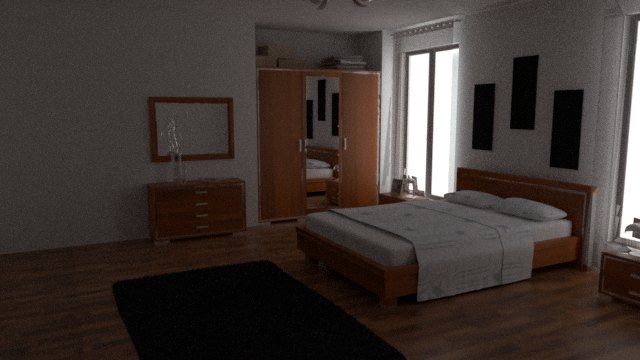}\\[1pt]
\includegraphics[width=\panelw]{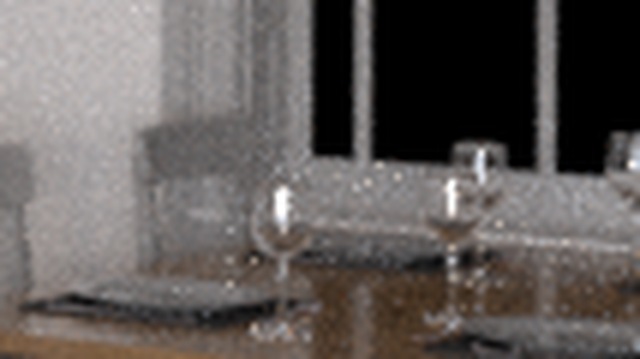}\hfill
\includegraphics[width=\panelw]{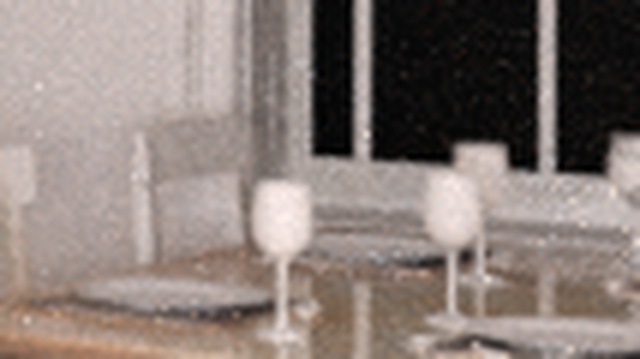}\hfill
\includegraphics[width=\panelw]{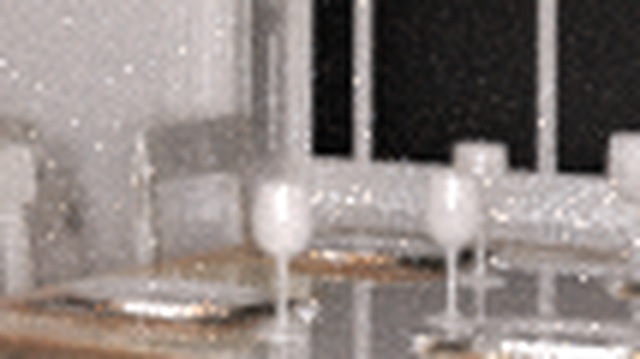}\hfill
\includegraphics[width=\panelw]{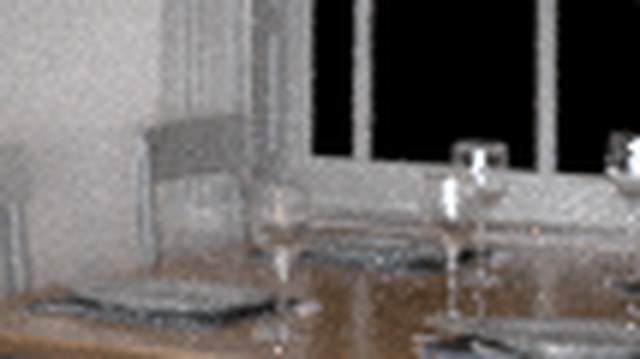}\\[1pt]
\includegraphics[width=\panelw]{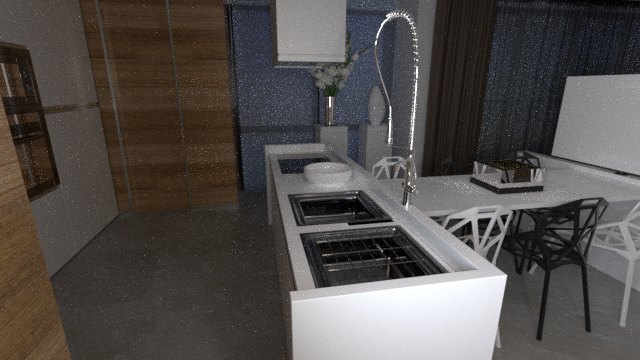}\hfill
\includegraphics[width=\panelw]{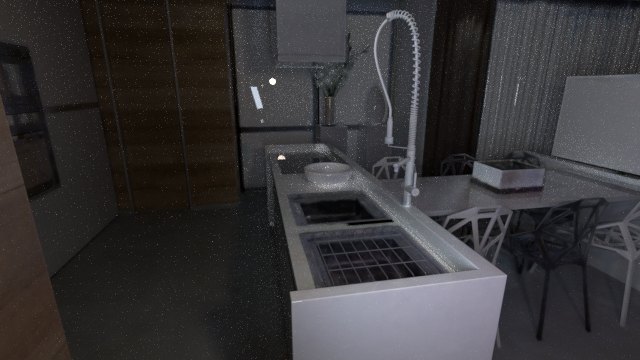}\hfill
\includegraphics[width=\panelw]{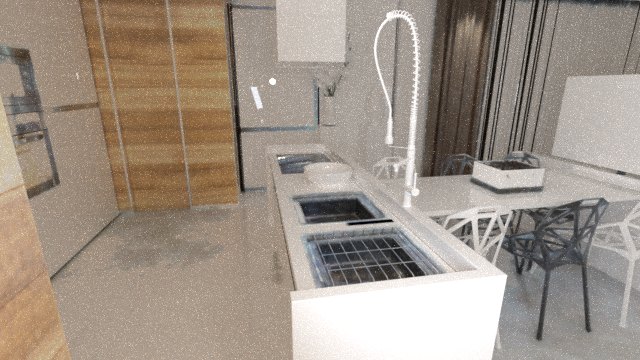}\hfill
\includegraphics[width=\panelw]{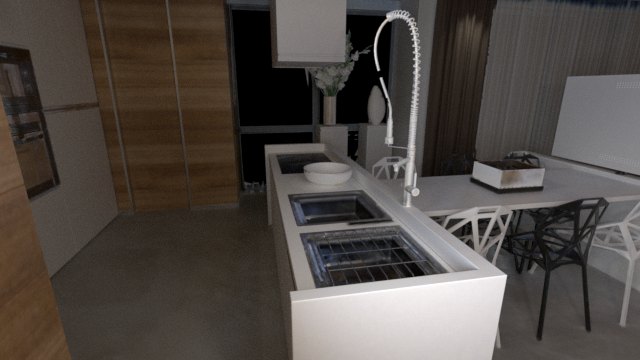}
\caption{Failure cases, from held-out cameras. Rows 1--2: the bedroom, lit through a translucent object, under a low
sun with an outdoor environment map (illustration, not scored) and under each method's own lights next to the photo.
Row 3: wine glasses under the first new set-up, enlarged six times. Row 4: the apartment under the first new set-up,
with its own lamps switched off; AIR's export renders the window behind the tap black.}
\label{fig:failures}
\end{figure*}

\begin{figure*}[tp]
\centering
\setlength{\panelw}{0.329\textwidth}
\includegraphics[width=\panelw]{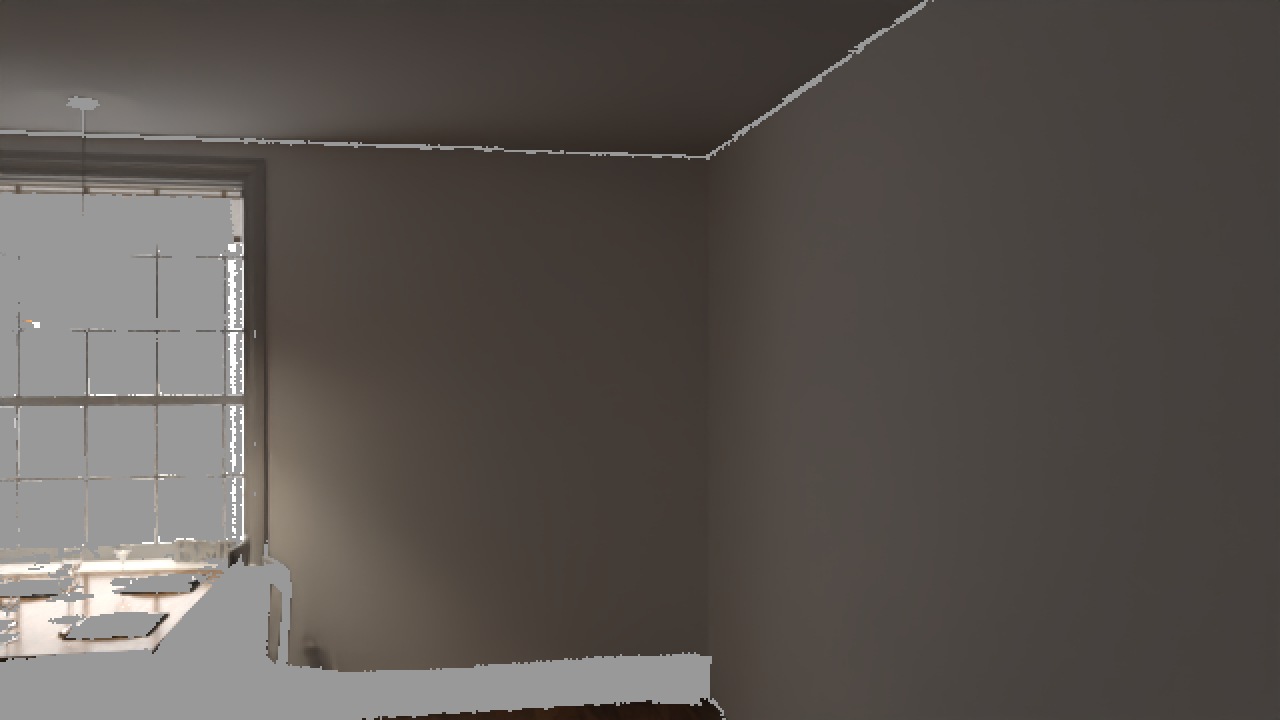}\hfill
\includegraphics[width=\panelw]{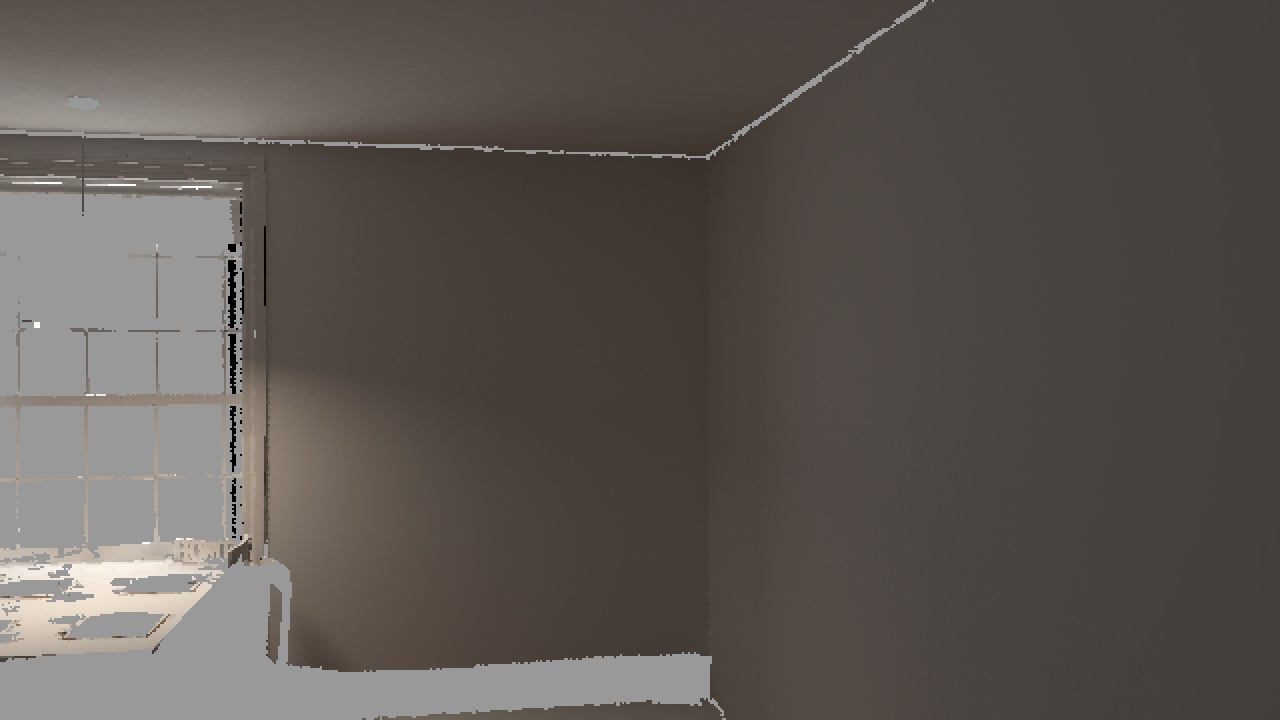}\hfill
\includegraphics[width=\panelw]{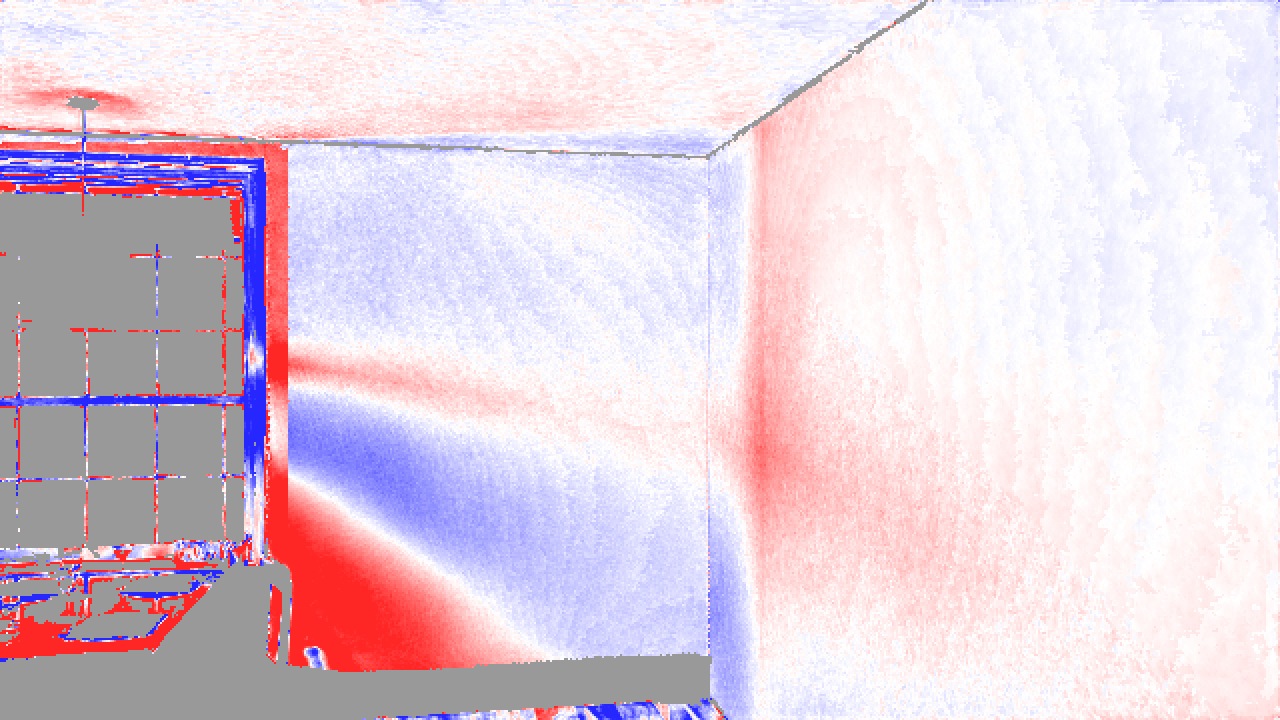}\\[1pt]
\makebox[\panelw]{\small (a) Photo, uniform regions}\hfill
\makebox[\panelw]{\small (b) Fitted incoming light $E/\pi$}\hfill
\makebox[\panelw]{\small (c) $\log I - \log E/\pi$ minus region median}
\caption{Light-fit evidence on the kitchen's uniform regions, in a training view chosen to show the wall next to the
window; other surfaces gray. (a), (b) on the same scale. (c) natural log; red: photo brighter than predicted
($+0.3$, $\times 1.35$, saturates), blue: darker ($-0.3$, $\times 0.74$). The structure near the window and the
pendant, and the weaker band on the far wall, is what the fitted lights do not explain.}
\label{fig:evidence}
\end{figure*}

\begin{figure*}[tp]
\centering
\setlength{\panelw}{0.245\textwidth}
\makebox[\panelw]{\small Photo}\hfill\makebox[\panelw]{\small Incoming light $E/\pi$}\hfill
\makebox[\panelw]{\small Albedo}\hfill\makebox[\panelw]{\small Highlight layer}\\[1pt]
\includegraphics[width=\panelw]{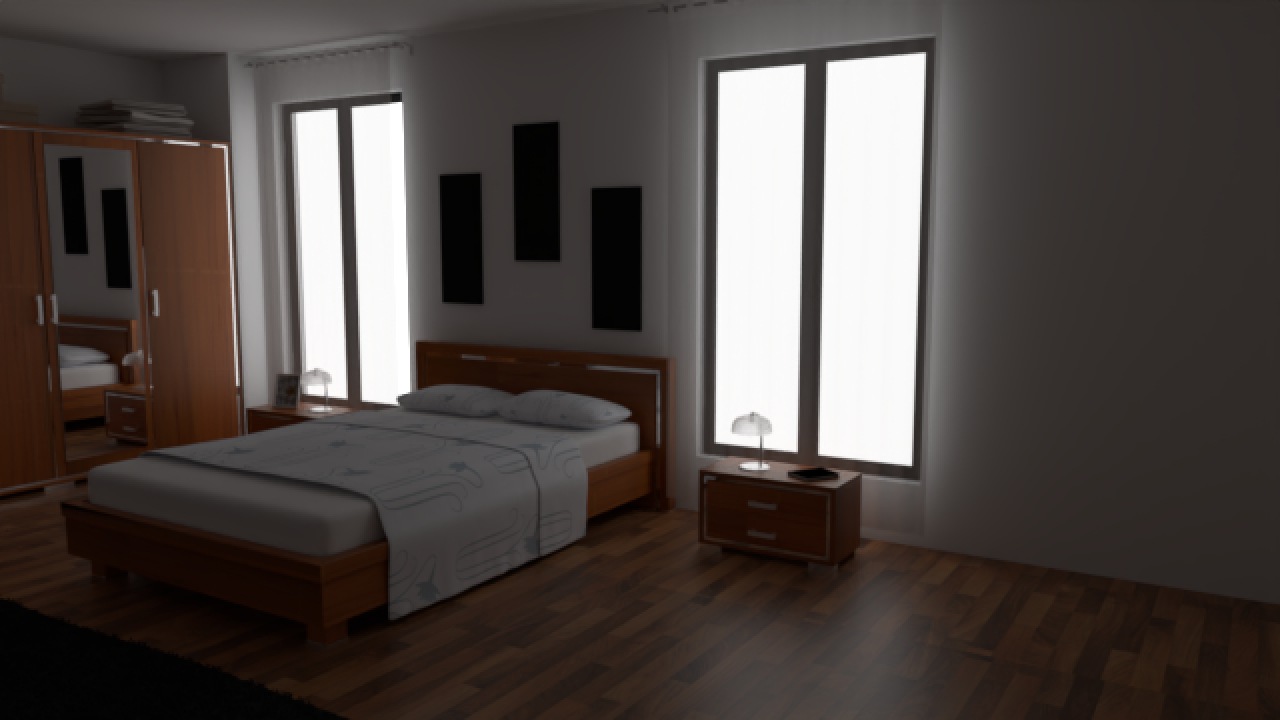}\hfill
\includegraphics[width=\panelw]{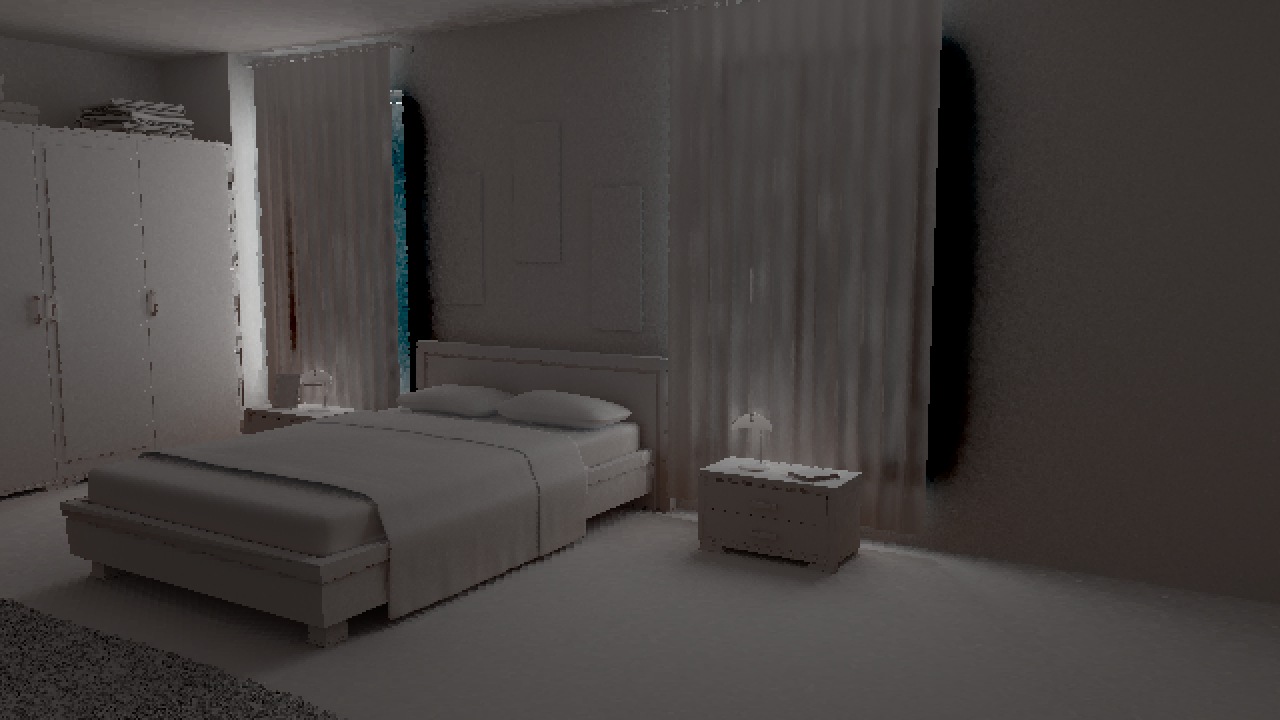}\hfill
\includegraphics[width=\panelw]{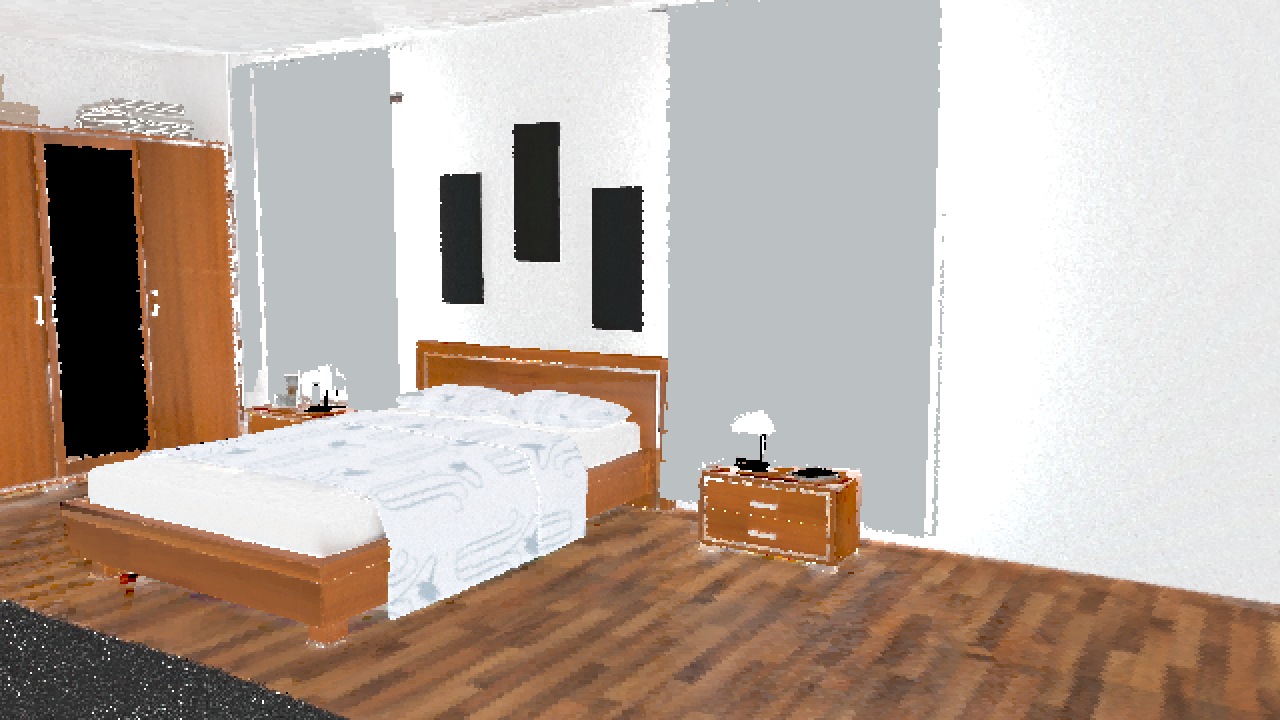}\hfill
\includegraphics[width=\panelw]{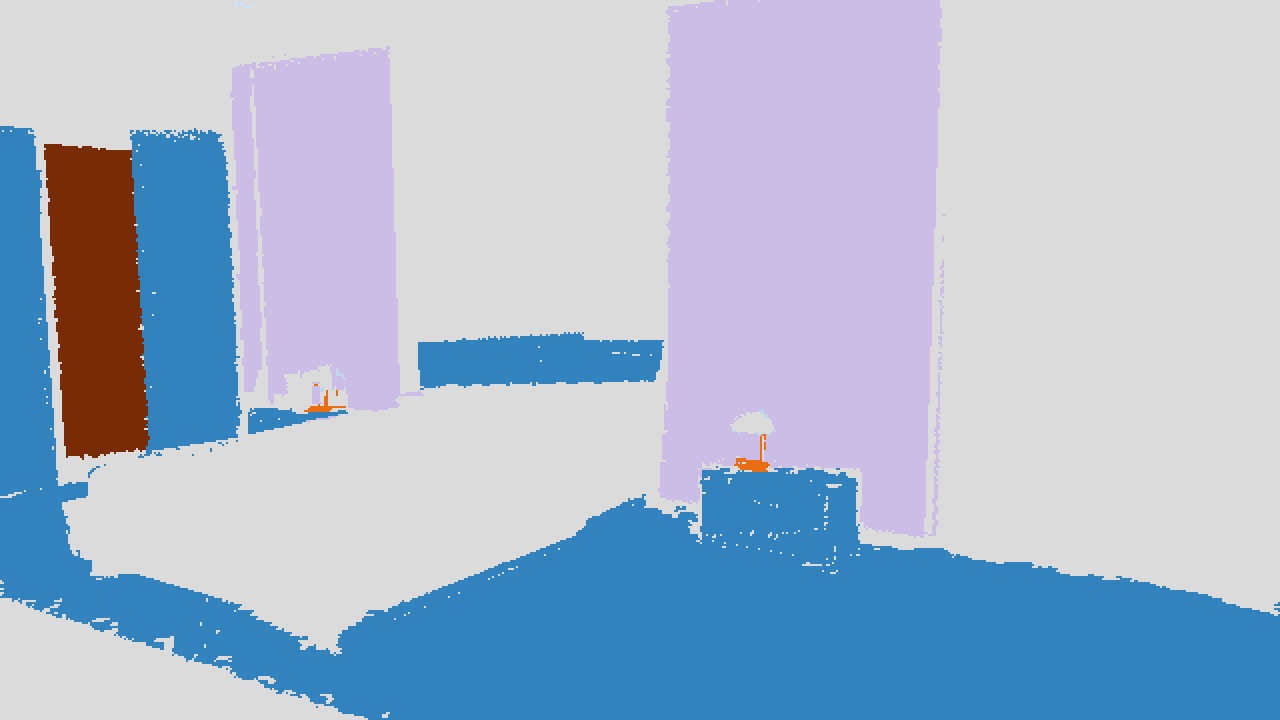}\\[1pt]
\includegraphics[width=\panelw]{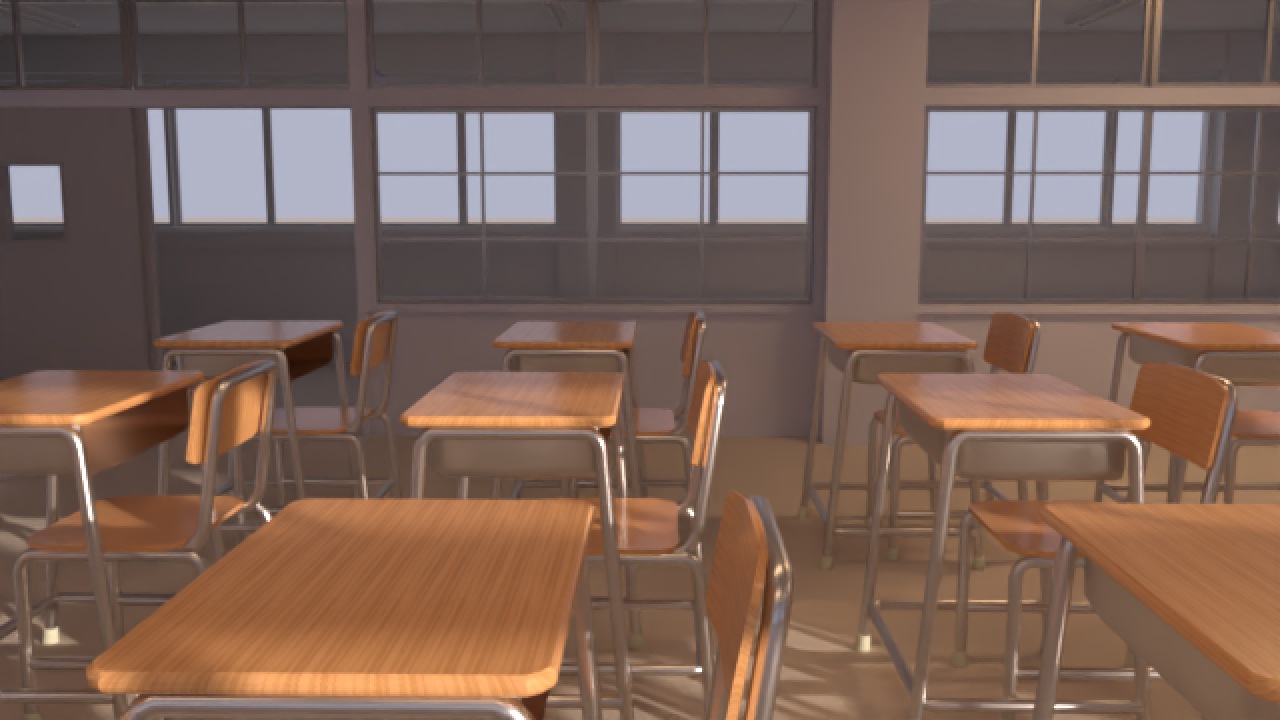}\hfill
\includegraphics[width=\panelw]{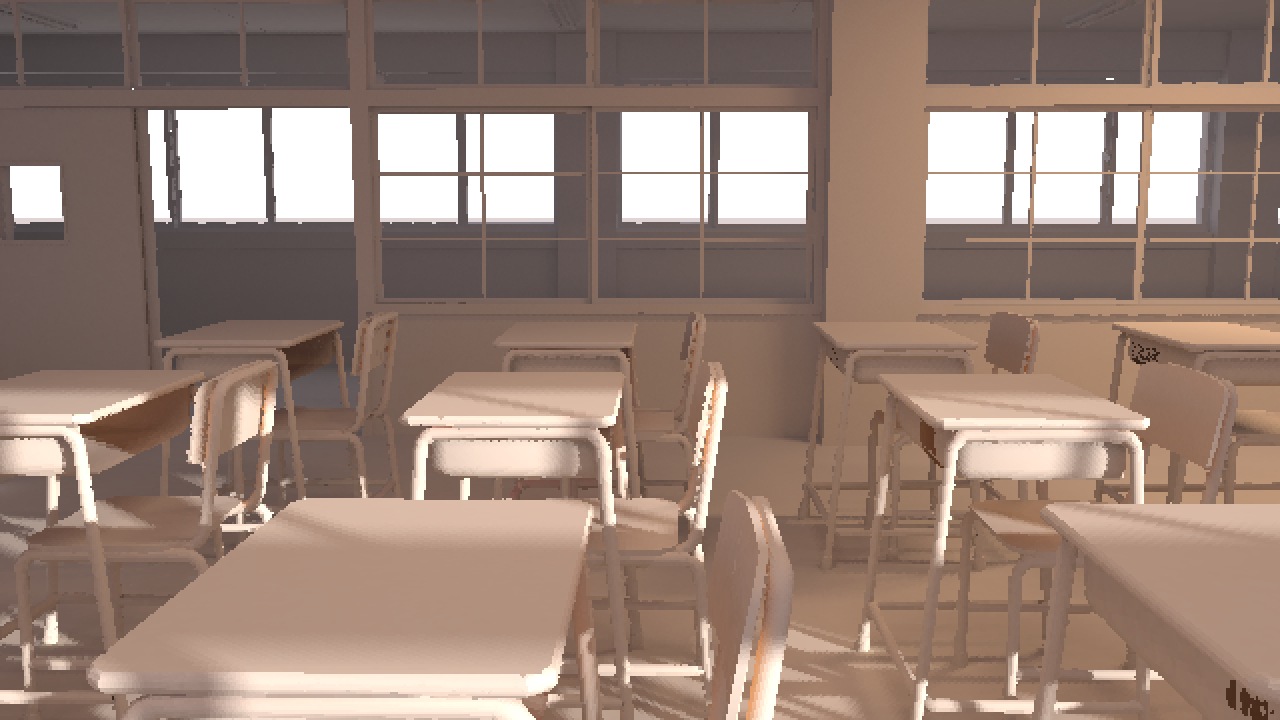}\hfill
\includegraphics[width=\panelw]{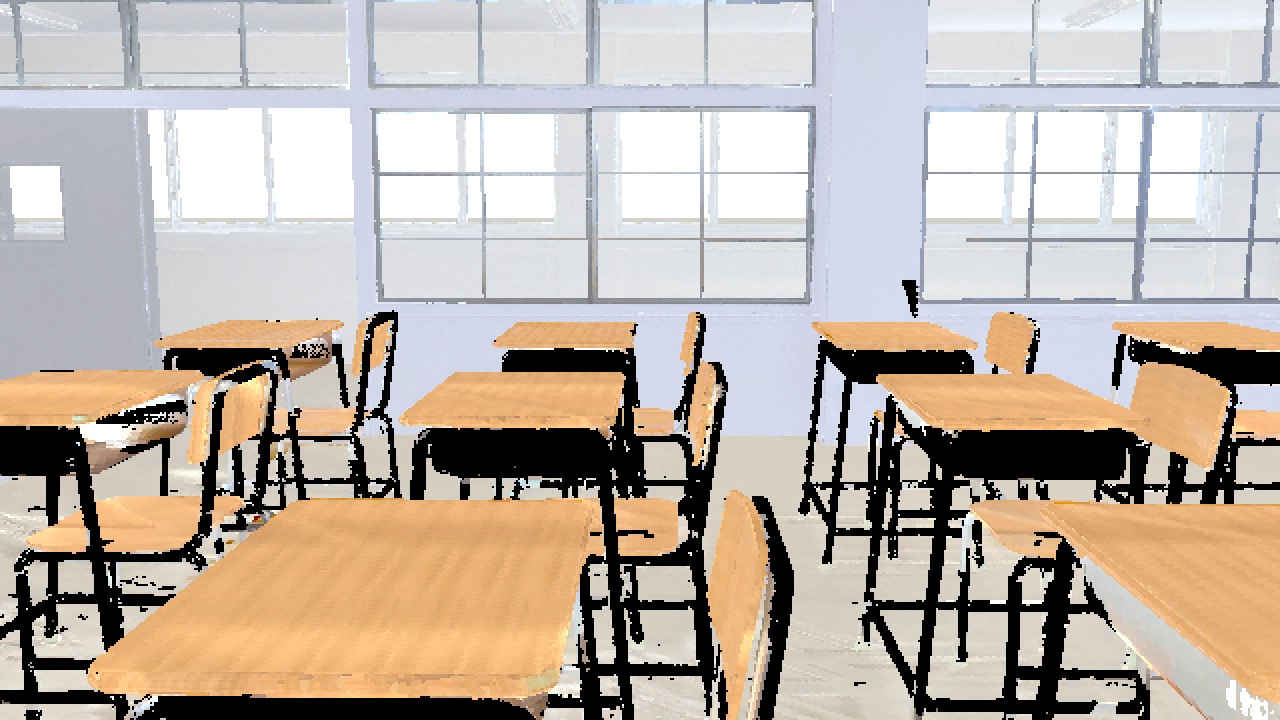}\hfill
\includegraphics[width=\panelw]{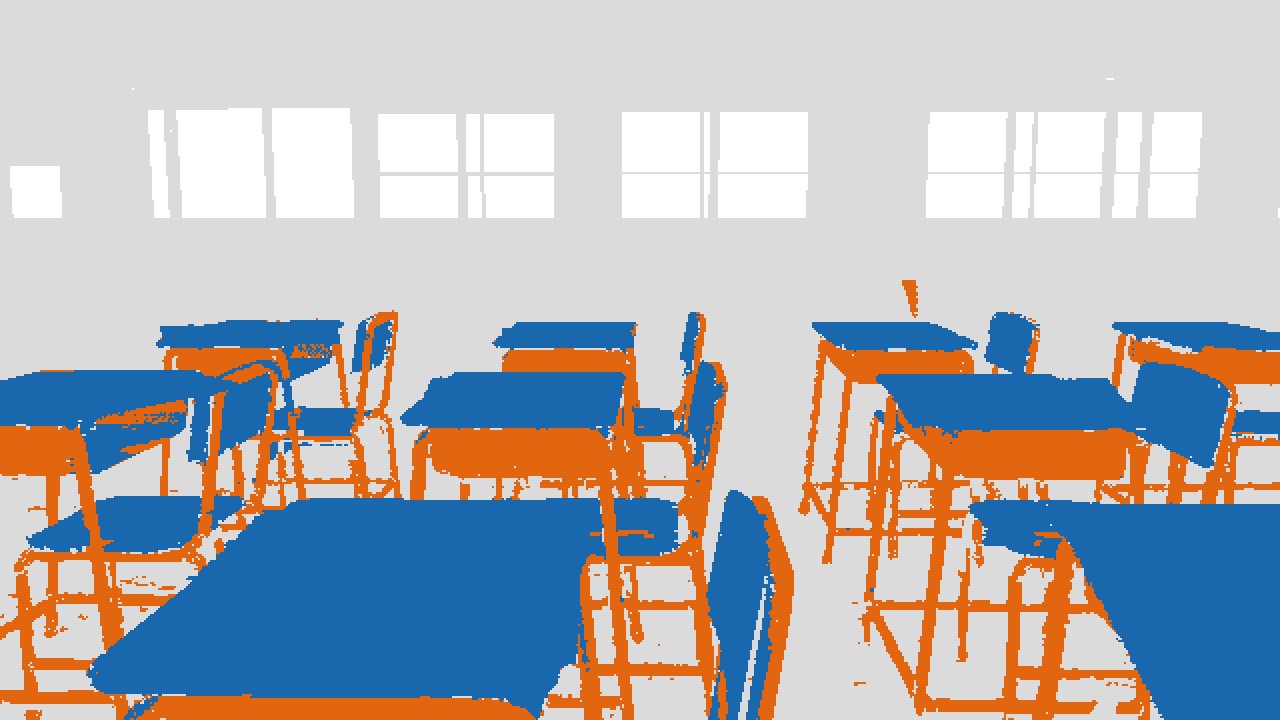}\\[1pt]
\includegraphics[width=\panelw]{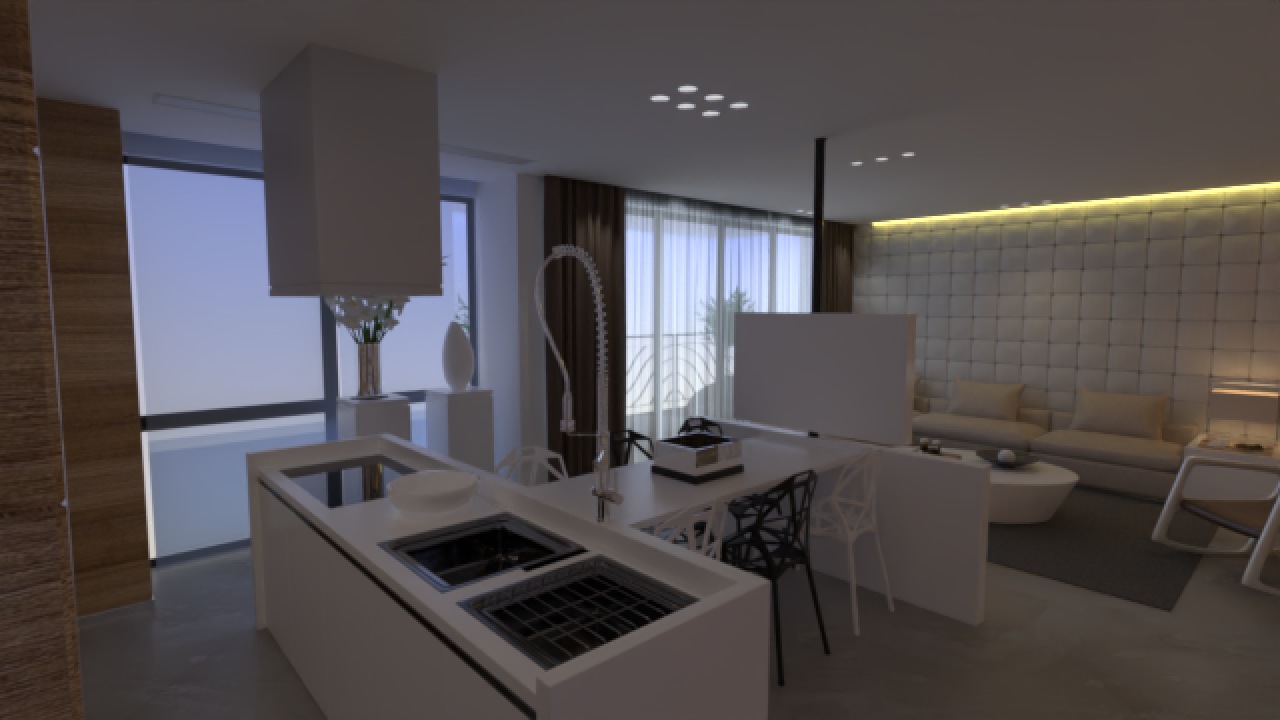}\hfill
\includegraphics[width=\panelw]{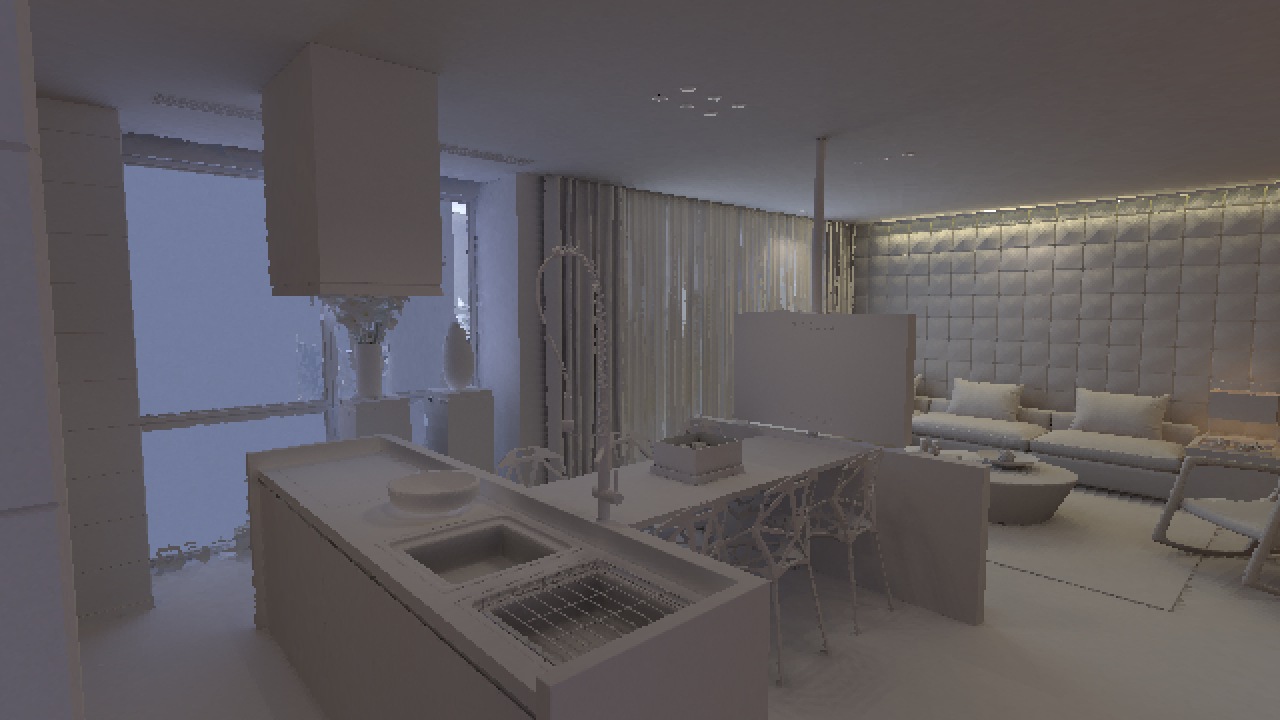}\hfill
\includegraphics[width=\panelw]{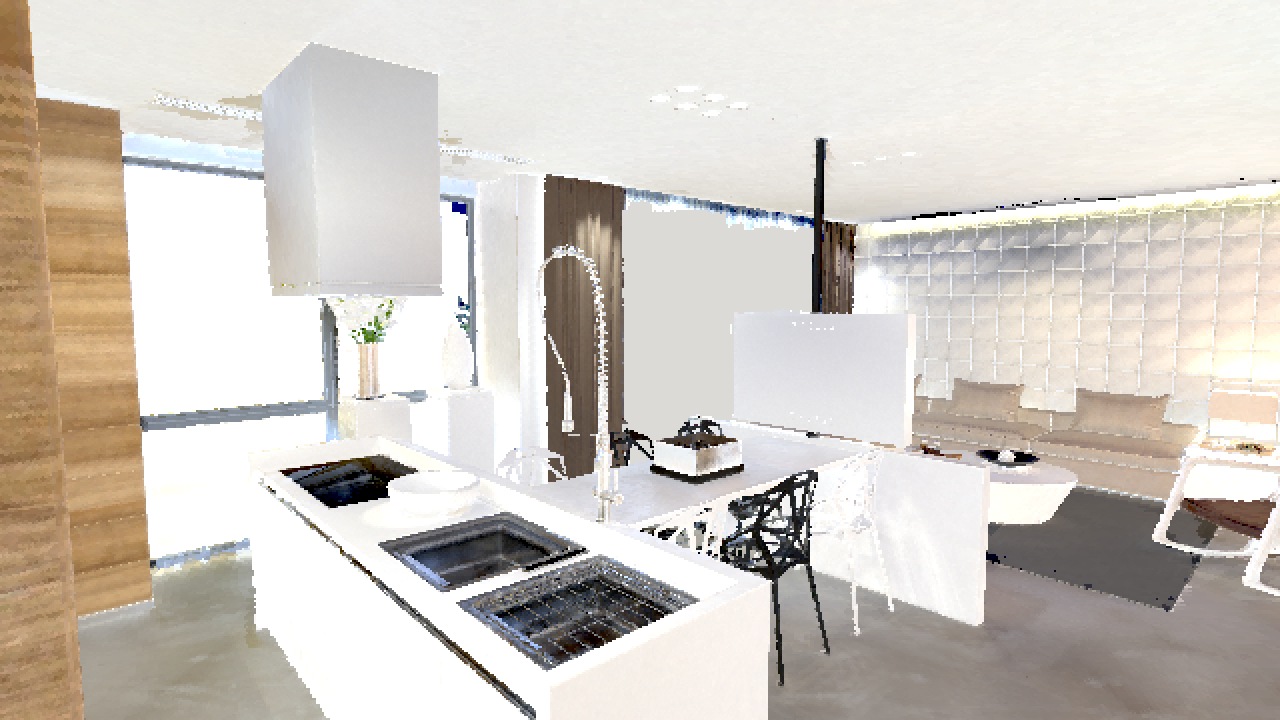}\hfill
\includegraphics[width=\panelw]{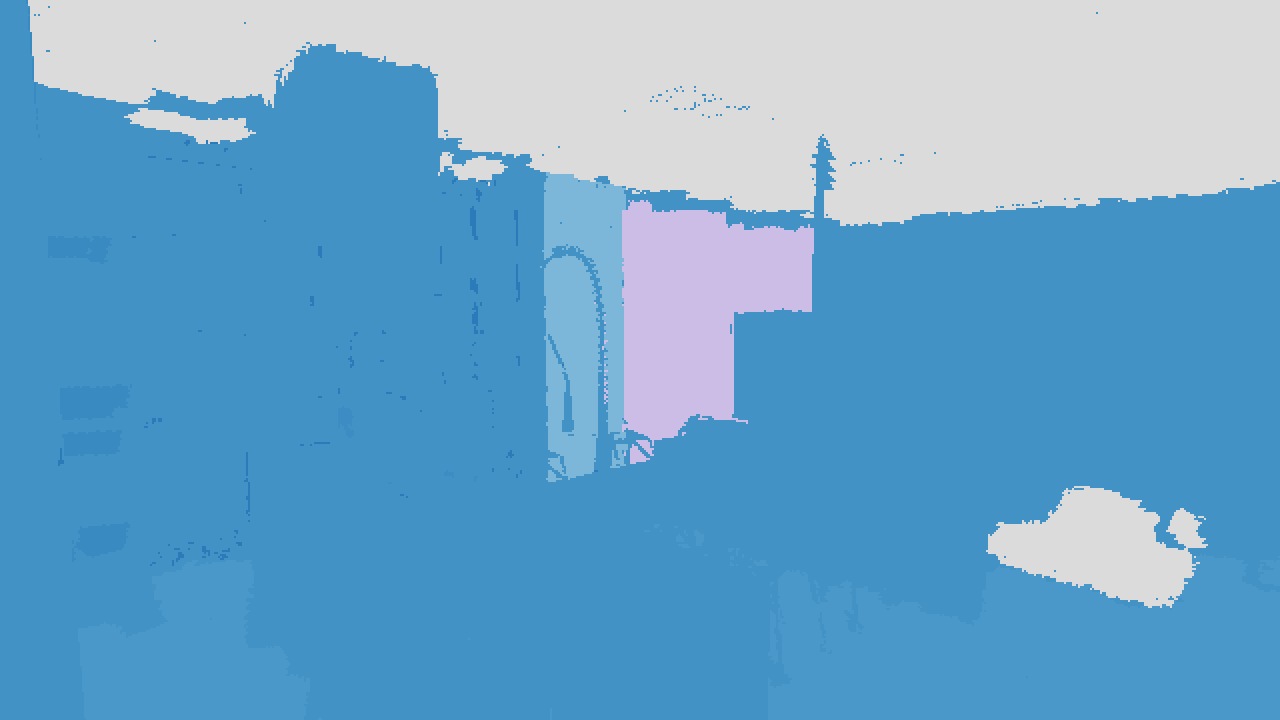}
\caption{Per-texel results in the bedroom, the classroom and the apartment (top to bottom), from training cameras;
colors as in Figure~\ref{fig:pipeline}, mirrors shown as smooth metal. Visible errors: dark bands next to both bedroom
windows in $E/\pi$, gray translucent objects in the bedroom, and one highlight layer over most of the apartment, where the photos did not allow the large default region to become matte despite its \emph{matte} fact.}
\label{fig:maps}
\end{figure*}

Both optimization baselines let no light pass through any surface and choose the emitters early by a fixed rule, and
they fail most visibly on translucent objects, glass and small lamps (Figure~\ref{fig:failures}).

\paragraph{Translucent objects.}
In the bedroom the daylight comes through a translucent object in front of the window. FIPT puts almost all of its
emitters on the object itself. The object then blocks a low sun outside, which we show as an unscored illustration,
and the room is rendered at 0.17 of the true brightness (Figure~\ref{fig:failures}, first row). IRIS sees the window
only through the object, finds few emitters and lights the room to about a tenth of the photos' brightness. In
contrast, the agent marks the object as translucent and puts the window lights behind it.

\paragraph{Glass.}
Without transmission, both baselines turn the wine glasses into opaque, milky surfaces, 3.5 (IRIS) and 3.8 (FIPT)
times too bright under new light. IRIS also turns the saturated highlights on glasses and cutlery into about a
thousand small lights. The agent instead outlines the glasses as glass.

\paragraph{Small lamps.}
The apartment's many small lamps cover less than 0.1\% of the pixels. FIPT's emitter mask is penalized for every pixel
it covers and misses these lamps. The missing light goes into the albedo, which is 0.86 on average, and the room
becomes too bright under new light. IRIS makes the lamps almost black and the room too dark. AIR is also weak here,
but its brightness error is much smaller (Section~\ref{sec:comparison}).

\subsection{Analysis}
\label{sec:analysis}

\begin{figure}[t]
\centering
\includegraphics[width=\columnwidth]{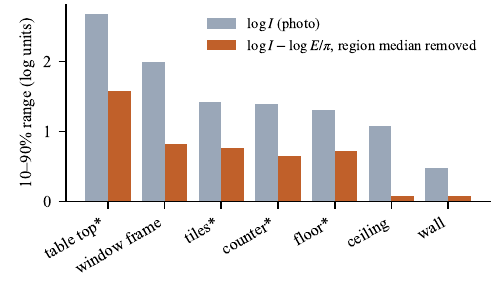}
\caption{Spread (10th to 90th percentile, natural log) of the photo value and of $\log I - \log E/\pi$ within each
uniform region of the kitchen, over 22 training views; computed from the photo rather than its diffuse part, with each
region's median removed. Textured regions (*) keep their texture and highlights.}
\label{fig:spread}
\end{figure}

\paragraph{Light-fit evidence.}
At a matte texel, $\log I - \log(E/\pi)$ is the log albedo, so with correctly fitted lights it should be constant
within a uniform region, up to the region's texture (Section~\ref{sec:lightfit}). On the kitchen wall the log photo value spans 0.48 between its
10th and 90th percentiles and 0.08 after dividing by the fitted incoming light, and on the ceiling 1.08 becomes 0.08
(Figures~\ref{fig:evidence} and~\ref{fig:spread}). On the plain window frame, however, this spread only falls from
2.00 to 0.83, and most of the remaining error lies next to the window, where a large nearby source lights the wall at
grazing angles. For the fitted strengths in the kitchen, the tools estimate standard errors of 6\% for the window, 14\% for the pendant lamp, and
47\% for the faint glow of the blind, which few surfaces see. In the bedroom the fitted incoming light is too dark in
bands next to both windows (Figure~\ref{fig:maps}).

\begin{table}[t]
\centering\small\setlength{\tabcolsep}{3pt}
\begin{tabular}{@{}llccl@{}}
\toprule
Region & Fact & Kept $m$ & Best $m$ & Verdict \\
\midrule
kettle$^\dagger$ & not metal & 0 & 0.84 & cannot tell \\
microwave$^\dagger$ & not metal & 0 & 0.73 & cannot tell \\
chairs & not metal & 0 & 0.51 & cannot tell \\
worktop & not metal & 0 & 0.75 & contradict \\
microwave window & not metal & 0 & 0.73 & contradict \\
pots & metal & 1 & 0.51 & contradict \\
placemats & not metal & 0 & 0.45 & contradict \\
floor & not metal & 0 & 0.21 & contradict \\
hob & not metal & 0 & 0.11 & contradict \\
\bottomrule
\end{tabular}
\caption{Metal facts in the kitchen with which the photos do not agree. The tools keep the agent's fact
(\emph{kept $m$}) and report the value that the photos alone would fit best (\emph{best $m$}). \emph{Cannot tell}:
keeping the fact costs the fit no more than the noise allows; \emph{contradict}: it costs more. The photos support
the fact in the 14 other regions. $^\dagger$Metal in the true scene.}
\label{tab:facts}
\end{table}

\paragraph{Whether a region is metal.}
To see whether the photos alone can decide if a region is metal, we look at the metallic value that fits them best
when the fact is left out, which the tools report while the result keeps the agent's fact ($m = 1$ or $m = 0$,
Section~\ref{sec:matfit}). Over the four rooms the photos support 37 of the 54 facts. In the other 17 regions, where
their verdict is \emph{cannot tell} (6) or \emph{contradict} (11), the best value lies between 0.11 and 0.86, as for
the wooden worktop (0.75) and the pots (0.51) in the kitchen (Table~\ref{tab:facts}). Such values describe no real
material, and in no region does the best value reach the opposite of the fact, for example a value near 0 for a region
declared metal. Even where the photos reject the fact's value, they therefore point to no material of their own, and
the metallic value comes from the fact. However, the facts themselves are not always right. In the kitchen, the
agent declared the kettle and the microwave not metal, while both are metal in the true scene. The tools report the best value to the agent so that it can reconsider such a fact, but in our runs it kept
these two facts despite their high best values (0.84 and 0.73).

\begin{table}[t]
\centering\small
\begin{tabular}{@{}lcc@{}}
\toprule
 & orig. & new \\
\midrule
Agent without tools, 72 labeled objects & 31.45 & 31.95 \\
Agent without tools, one stitched mesh & 27.36 & 28.20 \\
AIR (earlier tools), 72 labeled objects & 33.94 & 35.98 \\
AIR, one stitched mesh & 29.27 & 34.95 \\
\midrule
True scene, other seed & -- & 39.13 \\
\bottomrule
\end{tabular}
\caption{The bedroom with and without the true object labels (PSNR in dB).}
\label{tab:labels}
\end{table}

\paragraph{Object labels.}
To see what the missing object names cost, we compare with earlier runs in which the bedroom was given as 72 labeled
objects, each of one material. With these labels the agent without tools scores 4.1\dB{} higher under the original
light and 3.8\dB{} higher under new light (Table~\ref{tab:labels}). AIR was also run on the labeled bedroom, but with
an earlier version of its tools, so its two results do not isolate the effect of the labels.

\section{Limitations}

All our rooms are synthetic, with denoised rendered photos and the exact geometry that AIR assumes. Glass lamp shades
are recovered dark, and thin translucent objects gray with ragged edges (Figure~\ref{fig:maps}). Region borders,
which follow the agent's outlines, are ragged as well, and small objects can be missed. In the first kitchen run, the
wine glasses were not outlined and stayed solid until a review round fixed them. AIR is weak in the apartment, which
is lit by many small lamps. There, its export renders the window behind the tap black (Figure~\ref{fig:failures}),
and one highlight layer covers most of the room (Figure~\ref{fig:maps}). The room's large default region has the
\emph{matte} fact, but the photos did not allow a matte fit. Finally, each result is a single run, and we have not
measured the variation between runs.

\section{Conclusion}

We presented AIR, in which a vision-language agent decides which lights and regions exist and what each object is.
Measurement tools fit the light strengths and the material parameters with their uncertainty and report where the photos contradict the agent's
facts. Under lights that were never photographed, AIR reaches a higher PSNR in every room than two optimization
methods and than the same agent without our tools.

{\small
\bibliographystyle{abbrvnat}
\bibliography{refs}
}

\end{document}